\documentclass[10pt,a4paper]{article}

\usepackage[T1]{fontenc}
\usepackage{amsmath,mathtools,amssymb}
\usepackage{graphicx,relsize}
\usepackage{times}
\usepackage{multirow,lineno}
\usepackage{xcolor}
\usepackage{titlesec,etoolbox}
\usepackage{siunitx,booktabs,tabularx,ragged2e,threeparttable}
\usepackage[dvips]{xy}
\usepackage{microtype}
\usepackage{setspace}
\usepackage{booktabs}
\usepackage{xcolor}
\usepackage[numbers,sort&compress]{natbib}
\usepackage[colorlinks=true,
linkcolor=blue,
citecolor=blue,
urlcolor=blue]{hyperref}
\usepackage{orcidlink}
\usepackage[left=2cm,right=2cm,top=2cm,bottom=2cm]{geometry}

\titleformat{\section}
{\fontsize{10}{12}\selectfont\bfseries\raggedright} 
{\thesection.}
{0.3em}
{}
\titlespacing*{\section}{0pt}{10pt}{6pt}

\titleformat{\subsection}
{\fontsize{10}{12}\selectfont\bfseries\raggedright} 
{\thesubsection.}
{0.3em}
{}
\titlespacing*{\subsection}{0pt}{12pt}{6pt}

\titleformat{\subsubsection}
{\fontsize{10}{12}\selectfont\bfseries\itshape\raggedright}
{\thesubsubsection.}
{0.3em}
{}
\titlespacing*{\subsubsection}{0pt}{10pt}{6pt}

\title{Critical exponents, topological transitions, and physics-informed prediction in a low-order atmospheric circulation model}
\author{
    Ju Kang\textsuperscript{\orcidlink{0000-0003-3862-4065}*}
}
\date{}
\newcommand{\affil}[2]{%
    \textsuperscript{#1}#2%
}

\makeatletter
\renewcommand{\maketitle}{
    \begin{center}
        {\LARGE\bfseries \@title\par}
        \vspace{1em}  
        {\normalsize \@author\par}
        \vspace{-0.3em} 
        \setlength{\parskip}{1pt}
        \@date
    \end{center}
}
\makeatother
\begin{document}
    
    \maketitle
    
    \begin{center}
        \affil{}{Department of Mathematics and Physics, School of Artificial Intelligent Medicine, Guilin Medical University, Guilin 541199, China}\\
        \affil{*}{Corresponding author: \href{mailto:112026040@glmu.edu.cn}{112026040@glmu.edu.cn}}\\
    \end{center} 

    \begin{abstract}
        \noindent Revealing the complex dynamics of Lorenz-type systems remains a central challenge in climate science, where the identification and characterization of attractors are fundamental to numerical analysis. In this work, we uncover a topological transition from a conventional torus to a Möbius-band-shaped torus in a low-order atmospheric circulation model, and interpret it within the framework of a double-covering bifurcation, using Lyapunov bundle theory, where the dominant Lyapunov bundle changes from an annulus type to a Möbius type as a control parameter varies. Concurrently, we identify three distinct routes to chaos: homoclinic-type bursting, period-doubling cascades, and intermittent chaos. We derive amplitude equations near the Hopf onset and show that their quantitative validity is restricted to a narrow neighborhood of the onset; the period-doubling thresholds are therefore located by numerical continuation. Using these thresholds, we quantify the Feigenbaum scaling and the associated critical exponents, finding \(\delta=4.668\), \(\nu_T=0.451\), and \(\gamma=0.440\), in agreement with the universal values. We also examine the Shilnikov logarithmic period law and show that the long-period oscillation at \(b=1.9\) is not itself a homoclinic orbit, so it cannot serve as a direct measurement of the law. Using a hybrid physics-informed feed-forward network over 20 independent random seeds, we find that the physics residual increases the 50\% prediction horizon from \(22.27\pm5.12\) to \(23.61\pm5.17\) time units (about \(6\%\)), while the strict 10\% horizon is statistically unchanged (\(0.489\pm0.284\) versus \(0.502\pm0.322\)). Finally, we outline a data-facing pathway in which reanalysis-derived zonal-wind and wave amplitudes define effective Lorenz-84 variables, and in which the computed exponents and topological indicators serve as interpretable features for physics-informed machine-learning early warning. Our findings suggest that topological changes of invariant tori may serve as precursors to chaotic transitions, offering potential early-warning signals for abrupt regime shifts in atmospheric circulation. This work may enrich the nonlinear dynamics of climate models and provide a theoretical reference for connecting topological theory with predictability challenges.
        \vspace{0.3cm}
    \end{abstract}

    \section{Introduction}\label{intro}
    Lorenz systems \cite{Loren1963,Loren1984,Cun-zhengNing1990,A.C.Fowler1983,A.C.Fowler1982,GibbonJD1982} play a pivotal role in climatological analysis, exhibiting strange attractors that, in certain cases, provide a powerful framework for describing atmospheric behavior. Weather and climate prediction remain formidable challenges due to the inherent complexity and nonlinearity of atmospheric dynamics. Consequently, investigating the complex dynamics of Lorenz-type systems \cite{Loren1963,Loren1984} continues to be a major research focus.

    Over the years, numerous studies \cite{NicolisC1995,ZengY1997,YangSK2002,BroerH2002,LiY2006,KuznetsovNV2016,KuznetsovNV2021,ScullyJ2021,ChiaraCeciliaMaiocchi2018,JuliaCantisa2021,ChristopheLetellier2023} have revealed that the dynamical behavior of these systems is even richer than initially anticipated. For instance, an adaptive control strategy was proposed to suppress chaos in the Lorenz 1963 system under parameter uncertainties, demonstrating successful regulation of the state vector to a target point \cite{ZengY1997}. Another study showed that only partial state regulation could be achieved due to the structural constraints of the Lorenz system and the nature of the applied control \cite{YangSK2002}. More recently, scaling laws have been established linking the duration of transients to the rate of parameter change in the presence of chaotic attractors \cite{JuliaCantisa2021}. Additionally, the hidden boundary of practical stability in the Lorenz system has been analyzed, revealing a diversity of dynamical regimes and suggesting that the loss of global stability may be associated with the emergence of qualitatively different behaviors, particularly when comparing the real and complex Lorenz formulations \cite{KuznetsovNV2021}.

    Beyond the details of individual trajectories, a recurrent theme in complex systems is that abrupt changes in collective behavior are organized by bifurcations and critical transitions. Phase transitions and critical exponents have been used to characterize collective behavior in structured populations \cite{Perc2016,Perc2017}; discontinuous and explosive transitions have been identified in coupled oscillators \cite{Dai2020PRL,Dai2020CSF}; and complex-systems methods are increasingly applied to environmental and climate-related problems \cite{Jusup2022}. These studies suggest that local bifurcation analysis, quantitative scaling, and global topological diagnostics should be combined rather than treated as separate descriptions.

    Low-order models are not substitutes for comprehensive reanalysis or Earth-system models. They are controlled test beds in which bifurcation mechanisms can be isolated and then used to interpret observed variability. Reanalysis products such as ERA5 provide globally consistent fields from which zonal-mean winds and wave amplitudes can be projected onto low-order variables \cite{Hersbach2020}. Machine-learning methods are increasingly used to identify regime transitions and early-warning signals in such data \cite{Reichstein2019,Scheffer2009}. What is still missing is a quantitative bridge: local bifurcation diagnostics, critical exponents, and global topological indicators are rarely combined into a form that can be transferred from an idealized model to data. This work is intended to provide such a bridge at the level of a low-order model.

    In this work, we consider the low-order atmospheric circulation model (Lorenz 1984 model) \cite{Loren1984,NicolisC1995} as follows:
    
    \begin{equation}
        \begin{cases}
            \dot{x}=-ax-y^{2}-z^{2}+aF=f_{1}(x,y,z), \\
            \dot{y}=xy-bxz-y+G=f_{2}(x,y,z), \\
            \dot{z}=bxy+xz-z=f_{3}(x,y,z).  \\
        \end{cases}
        \label{eq1}
    \end{equation}
    The variable \( x \) represents the strength of the symmetric, globe-encircling westerly wind current, while \( y \) and \( z \) represent the strengths of the cosine and sine phases of the chain of superposed waves. The parameters \( F \) and \( G \) represent thermal forcings (for convenience, we denote \( a_{1} = aF \)), where \( F \) stands for the cross-latitude heating contrast, whereas \( G \) accounts for the heating contrast between continents and oceans. The parameter \( b \) represents the intensity of the advection of the waves by the westerly current.

    The variable \(x\) represents the strength of the symmetric, globe-encircling westerly wind current, while \(y\) and \(z\) represent the strengths of the cosine and sine phases of the chain of superposed waves. The parameters \(F\) and \(G\) represent thermal forcings (for convenience, we denote \(a_1 = aF\)), where \(F\) stands for the cross-latitude heating contrast, whereas \(G\) accounts for the heating contrast between continents and oceans. The parameter \(b\) represents the intensity of the advection of the waves by the westerly current.
    
    System (\ref{eq1}) has been extensively used in climatological research, often by coupling it with low-dimensional ocean dynamics models. Related studies \cite{NicolisC1995,BroerH2002,MasollerC1992,FangfangZhang2024,YongjianLiu2019,RamapuraNPremakumari2022,FuchenZhangi2016} have analyzed basic dynamical properties such as equilibria, stability, periodic attractors, Hopf bifurcations, and chaos. Rigorous computer-assisted proofs have established the existence and uniqueness of a Shil'nikov homoclinic in the Lorenz-84 model for a related parameter slice \cite{Capinski2017}; however, the detailed mechanisms underlying homoclinic bifurcations and the emergence of nontrivial topological structures like M\"obius bands in this system remain insufficiently explored. Here we address three questions: (i) how the saddle-focus organizes the observed bursting; (ii) whether the torus-to-M\"obius evolution can be interpreted within the dominant-Lyapunov-bundle and double-covering framework; and (iii) which critical exponents characterize the period-doubling cascade. In Sec.~\ref{Homoclinic-orbit} we examine the saddle-focus and the homoclinic-type bursting route; Sec.~\ref{Mobius} discusses the torus-to-M\"obius evolution; Sec.~\ref{Period-doubling} analyzes the period-doubling cascade and intermittent chaos; and Sec.~\ref{sec:critical} quantifies the critical exponents. Throughout, we distinguish the unstable homoclinic orbit from the stable relaxation oscillation that is actually observed.

    \section{Results}
    \subsection{Homoclinic-type bursting route to chaos}\label{Homoclinic-orbit}
    For system (\ref{eq1}), by setting \( \dot{x}=0, \dot{y}=0, \dot{z}=0 \), we obtain the fixed point \( E^{*}_{m}(x^{*},y^{*},z^{*}) \) (see Supplementary Materials (SM)~\ref{Appendix1}). The type of fixed point \(E^{*}_{m}\) can be determined based on the eigenvalues of the system's Jacobian matrix. For system (\ref{eq1}), the eigenvalues of the Jacobian matrix at the fixed point \(E^{*}_{m}\) are \( \lambda_{1} \), \( \lambda_{2,3}=\alpha\pm i\beta \), and they satisfy \( \lambda_{1}\alpha<0 \), \( \beta \neq 0 \), where \( \lambda_{1} \), \( \alpha \), and \( \beta \) are all real numbers. In such a case, the fixed point \(E^{*}_{m}\) is classified as a hyperbolic saddle-focus point \cite{Valentin2014,Efrosiniia2021,SergeyGonchenko2022}. If \(E^{*}_{m}\) is a hyperbolic saddle-focus point of system (\ref{eq1}), and \( \varGamma_{m, m+1} \) (for \( m = 1, ..., n \)) represents the trajectories connecting \(E^{*}_{m}\) and \(E^{*}_{m+1}\) in system (\ref{eq1}), where \( \varGamma = \bigcup\limits_{m=1}^{n}\left\lbrace   \bar{E}_{m}\bigcup \varGamma_{ m, m+1} \right\rbrace   \) is defined as the union of these trajectories, with \( \bar{E}_{1} = \bar{E}_{n+1} \) for \( n = 1 \), then \( \varGamma \) is referred to as the homoclinic orbit of system (\ref{eq1}) when \( n = 1 \), and it is called the heteroclinic orbit of system (\ref{eq1}) when \( n \geq 2 \). According to Shil'nikov's theorem \cite{Shilnikov1965,Shilnikov1970}, if system (\ref{eq1}) satisfies the following conditions: (1) \( \bar{E} \) is a saddle-focus point; (2) There is an orbit connecting \( \bar{E} \), then system (\ref{eq1}) has a homoclinic orbit \( \Gamma \).

    \begin{figure*}[!ht]
        \centering
        \includegraphics[width=17cm]{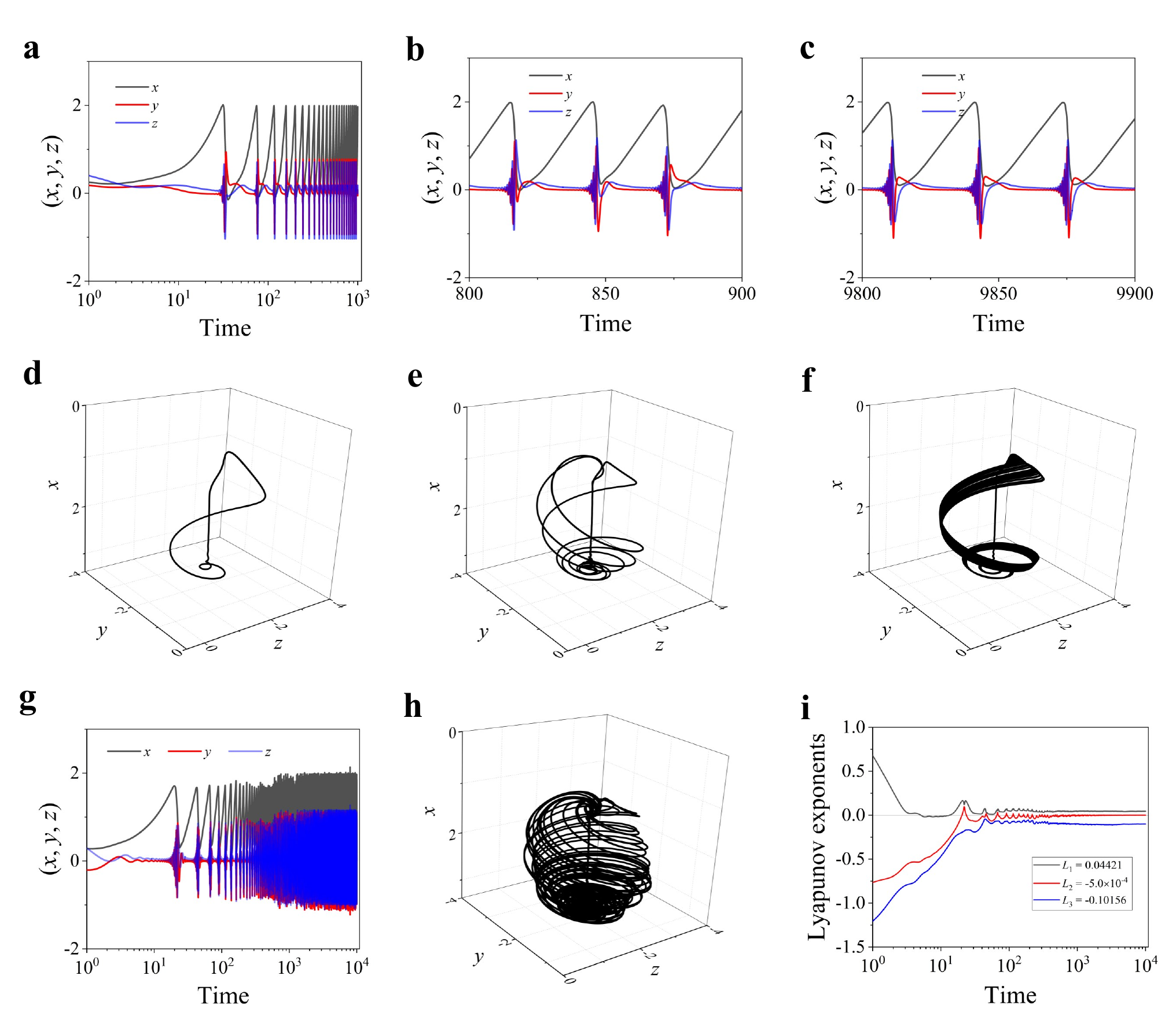}
        \caption{\label{Fig1} Homoclinic-type bursting leading to chaos. (a) Long-period relaxation oscillation at \( b = 1.9 \) that shadows the saddle-focus, followed by period-3 oscillation at \( b = 3.1 \) in (b), multi-period oscillation at \( b = 3.812 \) in (c), and finally, a transition to chaos via bursting at \( b = 4.9 \) in (h). Panels (d-f, h) show the corresponding 3D phase portraits. Panel (i) shows the Lyapunov exponents, where at least one is positive, confirming the chaotic nature of the dynamics in (g-h).}
    \end{figure*}

    Here, we employ numerical simulations to explore the homoclinic-type route in system (\ref{eq1}). As shown in Fig.~\ref{Fig1}a, d, for parameter values \( a = 0.006\), \(b = 1.9\), \(a_{1} = 0.09005\), \(G = 0.202\), the corresponding fixed point is \(  {E}^{*}(15.0016,-0.0028,0.0057) \). The eigenvalues of the Jacobian matrix (see SM~\ref{Appendix1}) at this fixed point are \( \lambda_{1}= -0.006\) and \( \lambda_{2,3}=\alpha\pm i\beta= 14.0016 \pm 28.503i \). It is evident that the conditions \( \lambda_{1}\alpha < 0 \) and \( \beta\neq0 \) are satisfied. Hence, the fixed point is a saddle-focus, and a homoclinic orbit may exist. For the Lorenz-84 system, the existence and uniqueness of a Shil'nikov
    homoclinic have been established by a computer-assisted proof for a related
    parameter slice \cite{Capinski2017}. The stable object in Fig.~\ref{Fig1}a, d is a long-period relaxation oscillation (\(T\approx42.16\)) that winds around the saddle-focus; it is not the homoclinic orbit itself, which is an unstable invariant set. Interestingly, we discovered that as the parameter \( b \) changes, system (\ref{eq1}) exhibits a sequence of relaxation and bursting behaviors. When \( b=3.1 \), the system demonstrates a period-3 oscillation (Fig.~\ref{Fig1}b, e). As we further increase \( b \) to 3.812, we observe a transition to a multi-periodic oscillation (Fig.~\ref{Fig1}c, f). Finally, the bursting mechanism leads to chaos at \( b = 4.9\) (Fig.~\ref{Fig1}g-h). This provides further support for the proposition by Li and Yorke \cite{Tien-Yien1975} that whenever a nonlinear dynamical system displays period-3 oscillations, it inevitably also exhibits chaos. Fig.~\ref{Fig1}i shows the Lyapunov exponents (\( L_{1}=0.04421, L_{2}=-5\times 10^{-4}, L_{3}=-0.10156 \)), with at least one being positive, confirming that the dynamics in Fig.~\ref{Fig1}g-h are chaotic.

    Moreover, Shilnikov-type homoclinic orbits of system (\ref{eq1}) can be obtained by employing the improved method proposed by Feng et al. \cite{Feng2013}, which incorporates the Padé approximant and the analytic solution in the neighborhood of the initial value to match the one-dimensional and two-dimensional manifolds of the saddle-focus. This approach yields not only the explicit analytical expressions of the homoclinic orbits but also the bifurcation parameter value and initial point position directly. The detailed derivation is given in SM~Sec.~\ref{homoclinic orbital}.

    \begin{figure*}[!ht]
        \centering
        \includegraphics[width=17cm]{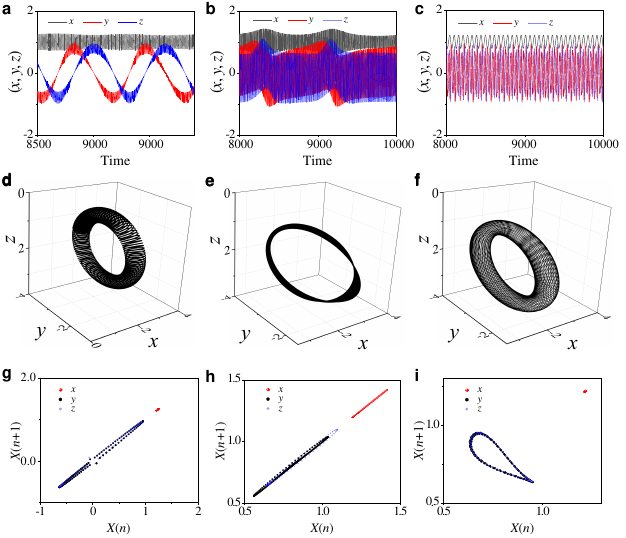}
        \caption{\label{Fig3} The occurrence of Möbius tori in the dynamical evolution. Panels (a-c) show quasi-periodic time series obtained from numerical simulations. The corresponding phase diagrams and Poincaré maps are presented in (d-f) and (g-i), respectively. Parameters: \( a =0.000125 , a_{1} =0.62 , G = 0.0012 \). Specifically, for (a, d, g), \( b =0.1 \); for (b, e, h), \( b =1.105 \); and for (c, f, i), \( b =1.915 \).}
    \end{figure*}
    \subsection{Möbius band formation in torus evolution}\label{Mobius}
    A Möbius band is a three-dimensional surface known for its unique characteristic of having only one side and one edge. It possesses many intriguing properties; for instance, cutting a Möbius band along its center does not yield two separate strips but instead creates a single band twisted twice before rejoining. Here, we identify a dynamic transition from a torus to a Möbius band and back to a torus in the low-order atmospheric circulation model, as depicted in Fig.~\ref{Fig3}d-f. As shown in Fig.~\ref{Fig3}a-c, the time series exhibits quasi-periodic oscillatory dynamics. However, in the 3D phase space, different characteristics emerge. Fig.~\ref{Fig3}d represents a torus formed by helical winding; Fig.~\ref{Fig3}e is a surface (Möbius band) with only one side; and Fig.~\ref{Fig3}f consists of a torus formed by intersecting lines on the surface. The Poincaré maps (Fig.~\ref{Fig3}g-i) further confirm that the dynamics in Fig.~\ref{Fig3}a-c are quasi-periodic.

    The topological transition from a torus to a Möbius band observed in Fig.~\ref{Fig3} can be understood within the framework of torus bifurcation theory in three-dimensional nonlinear dynamical systems \cite{Muni2024, Mondal2017}. In continuous-time systems, a quasi-periodic orbit corresponding to a 2-torus appears as an invariant closed curve (ICC) on a Poincaré section \cite{Endo}. The stability and bifurcation type of this ICC are governed by its Dominant Lyapunov Bundle (DLB), which can be classified into four types: \(A^+\) (annulus, orientation preserving), \(A^-\) (annulus, orientation reversing), \(M\) (Möbius band), and \(F\) (focus) \cite{Endo, Patra2017}. 
    A transition from type A or A- to type M DLB signifies a \textit{double-covering bifurcation} \cite{Endo}, where the original 1-torus on the Poincaré section doubles to form a single closed curve with the topology of a Möbius strip \cite{Mondal2017, Patra2017}. For the 2-torus in the flow, this corresponds to the creation of a Möbius-band-shaped torus \cite{Muni2024}. 
    
    In the present system, as the parameter \(b\) varies, the DLB of the invariant closed curve on the Poincaré section changes. For \(b=0.1\) (Fig.~\ref{Fig3}d, g), the DLB is of type A or A-, consistent with a stable conventional torus. At \(b=1.105\) (Fig.~\ref{Fig3}e, h), the Poincaré section is consistent with type M, suggesting a double-covering bifurcation. Consequently, the original torus appears to evolve into a Möbius band, as observed in the phase portrait. For \(b=1.915\) (Fig.~\ref{Fig3}f, i), the DLB is consistent with a reverse transition to type A or A-, and the Möbius band appears to transform back into a conventional torus. This interpretation is consistent with the numerical observations and provides a theoretical framework for the observed topology; a quantitative confirmation would require computing the normal multiplier and the \(\mathbb{Z}_2\) holonomy.

	\subsection{Period-doubling bifurcation route to chaos and intermittent chaos }\label{Period-doubling}
	One of the major paradigms in nonlinear dynamics is the concept that period-doubling bifurcations lead to chaos. In such bifurcations, as a parameter changes, the alternating extrema of a periodic orbit take on different values, leading to a doubling of the oscillation period, eventually culminating in chaos. Here, we have discovered a route to spiral chaos in a low-order atmospheric circulation model through a cascade of period-doubling bifurcations. This phenomenon is illustrated in Fig.~\ref{Fig5}, with fixed values of \( a = 0.002 \), \( a_{1} = 8 \), and \( G = 4 \), as the parameter \( b \) is increased. At \(b=3.9\) the system exhibits a stable periodic orbit (Fig.~\ref{Fig5}a, e), which we use as the starting point for the cascade. As \( b \) is further increased, this periodic orbit loses its stability and gives way to a period-2 orbit at \( b = 4.0488 \) and a period-4 orbit at \( b = 4.3253 \) (Fig.~\ref{Fig5}b-c, f-g) through two initial period-doubling bifurcations.
	
	To provide an analytical foundation for the observed period-doubling cascade, we apply the method of multiple scales \cite{Belhaq1999, Nayfeh1973} to derive amplitude equations governing the stability of the periodic orbit near the Hopf bifurcation. The detailed derivation is presented in SM~Sec.~\ref{Appendix3}. The main results are summarized as follows.
	
    By introducing a small perturbation around the Hopf point \(b=b_H\) and expanding the state variables as
    \begin{equation}
	\begin{cases}
		x = x^* + \epsilon x_1 + \epsilon^2 x_2 + \cdots,\\
		y = y^* + \epsilon y_1 + \epsilon^2 y_2 + \cdots,\\
		z = z^* + \epsilon z_1 + \epsilon^2 z_2 + \cdots,
		\end{cases}
		\label{expanding series}	
    \end{equation}
		with \(b = b_H + \epsilon^2 \mu_2\), we obtain at first order a linear system whose solution is
	\begin{equation}
		\mathbf{U}_1 = \sum_{j=1}^{3} \mathbf{v}_j \left[ A_j(T_2) e^{i \frac{j}{q} \omega T_0} + \text{c.c.} \right],
		\label{expanding_solution}
	\end{equation}
		where \(q=1\) corresponds to the fundamental (period-1) orbit and \(q=2\) to the subharmonic (period-2) orbit. This ansatz is formal: it retains the fundamental mode together with the harmonics generated at higher order, rather than three independent linear eigenmodes, and the derivation is not used for quantitative predictions. The solvability conditions at third order yield amplitude equations for the real amplitudes \(a_j\) (see SM~Sec.~\ref{Appendix3}, Eq.~(\ref{C10})). For the parameters \(a=0.002\), \(a_1=8\), \(G=4\), the solvability conditions yield algebraic conditions for the first and second period-doubling bifurcations of the form
    \begin{equation}
	\begin{cases}
		-1 + C_1 \mu_{\mathrm{PD1}} + C_2 \mu_{\mathrm{PD1}}^3 = 0,\\
		-1 + C_3 \mu_{\mathrm{PD2}} + C_4 \mu_{\mathrm{PD2}}^3 = 0,\\
		\end{cases}
	\label{second period-doubling bifurcations}	
	\end{equation}
		where the constants \(C_1,\dots,C_4\) depend on the system parameters and the eigenvectors. The leading-order calculation in SM Sec.~\ref{Appendix3} determines the structure of these equations, but not all coefficients are obtained at the order retained there; consequently, we do not use (\ref{second period-doubling bifurcations}) as a quantitative prediction.

		The weakly nonlinear expansion is asymptotically valid only for \(|b-b_H|\ll1\). Solving the Hopf condition \(\operatorname{Re}\lambda_{2,3}=0\) for the relevant equilibrium branch gives \(b_H\simeq0.718\), whereas the first period-doubling occurs at \(b_1=4.04880\); hence \(b_1-b_H\simeq3.33\). The expansion is therefore far outside its quantitative range, and estimates such as \(b_{\mathrm{PD1}}\approx4.30\) and \(b_{\mathrm{PD2}}\approx4.38\) are not asymptotic predictions and should not be compared with the numerical thresholds as if they were.

		Instead, we locate the period-doubling thresholds by numerical continuation of periodic orbits and by monitoring all Floquet multipliers. The refined values are \(b_1=4.04880\), \(b_2=4.32532\), \(b_3=4.38543\), \(b_4=4.39834\), \(b_5=4.40111\), and \(b_6=4.40171\). The successive interval ratios are
		\begin{equation}
			\sigma_2=4.6006,\quad \sigma_3=4.6525,\quad \sigma_4=4.6637,\quad \sigma_5=4.6681,
			\label{refined-sigma}
		\end{equation}
		which converge rapidly to the universal Feigenbaum constant \(\sigma = 4.6692\cdots\) \cite{Feigenbaum1980b,Feigenbaum1980}. This confirms that the period-doubling cascade in the Lorenz-84 system follows the universal scaling law, and the refined thresholds provide reliable benchmarks for the critical-exponent analysis in Sec.~\ref{sec:critical}.
	
\begin{figure*}[!ht]
		\centering
		\includegraphics[width=17cm]{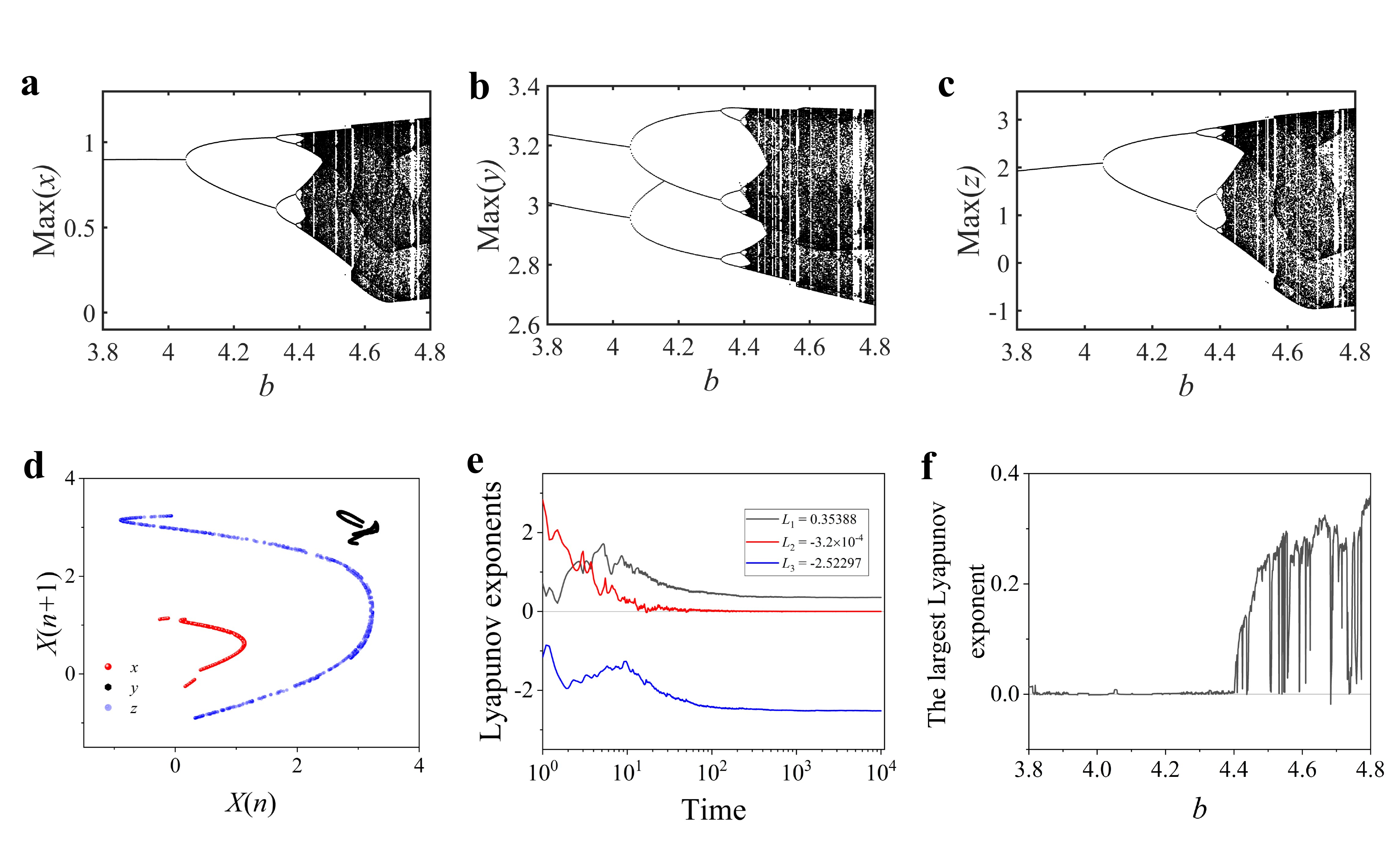}
		\caption{\label{Fig6} Period-doubling bifurcation diagrams corresponding to the variation of parameter \( b \). (a-c) Maxima for the variables \( x \), \( y \), and \( z \), respectively. (d-e) Chaotic dynamics corresponding to Fig.~\ref{Fig5}d, h as shown in the Poincare map and Lyapunov exponents. (f) Bifurcation diagrams Fig. 4a-c corresponding to the largest Lyapunov exponent. The parameters \( a = 0.002, a_{1} = 8, G = 4 \).}
	\end{figure*}

	Finally, at \( b = 4.7 \), period-doubling chaotic attractors appear in system (\ref{eq1}) (Fig.~\ref{Fig5}d, h). The Poincaré map (Fig.~\ref{Fig6}d) and the Lyapunov exponents (Fig.~\ref{Fig6}e) corresponding to Fig.~\ref{Fig5}d, h further confirm the existence of chaotic attractors.	
	
	To explicitly illustrate the dynamic transition between nonchaos and chaos with the increase of bifurcation parameter \( b \), bifurcation diagrams are plotted. Fig.~\ref{Fig6}a-c depict the bifurcation diagrams of the low-order atmospheric circulation model for successive maxima of the variables \( x, y, z \). The initial condition is \( (x_{01},y_{01},z_{01}) = (1,1,1) \). Firstly, we observe that the period-doubling bifurcation initiates a path to chaos (Fig.~\ref{Fig6}a-c). Secondly, as the system enters the chaotic zone, periodic windows can repeatedly emerge. Within these periodic windows, a cascade of period-doubling events also occurs, giving rise to multi-periodic behaviors. We note that the two bifurcation diagrams (Fig.~\ref{Fig6}a, c) exhibit strong similarity, while the bifurcation diagram (Fig.~\ref{Fig6}b) showcases distinctly different dynamics. The period-doubling of variable \( y \) (Fig.~\ref{Fig6}b) progresses faster than for \( x, z \) (Fig.~\ref{Fig6}a, c) with increasing \( b \). Furthermore, period-3 (Fig.~\ref{Fig6}b) can be observed in the evolutionary dynamics of variable \( y \), suggesting that chaos is inherent to system (\ref{eq1}). Finally, when the periodic windows end, the system may experience chaos bands (Fig.~\ref{Fig6}a, c). Additionally, the bifurcation diagrams Fig.~\ref{Fig6}a-c correspond to the largest Lyapunov exponent as shown in Fig.~\ref{Fig6}f. When \( b \) exceeds 4.4, the largest Lyapunov exponent becomes positive, providing further evidence that system (\ref{eq1}) exhibits chaotic motion.	
	
	The first Feigenbaum constant \cite{Feigenbaum1980b,Feigenbaum1980} is the limiting ratio of successive bifurcation intervals:
	\begin{equation}
		\lim_{n\rightarrow\infty}\dfrac{b_{n}-b_{n-1}}{b_{n+1}-b_{n}}=\delta=4.669201609\ldots,
		\label{Feigenbaum}
	\end{equation}
	 \(b_n\) is the \(n\)-th period-doubling threshold. For the thresholds 4.04880, 4.32532, 4.38543, 4.39834, 4.40111, and 4.40171 in Fig.~\ref{Fig6}a, the successive ratios are 4.6006, 4.6525, 4.6637, and 4.6681, indicating that the limit of 4.6692 is approached very quickly.
	
	In addition to the period-doubling route to chaos, the low-order atmospheric circulation model can also exhibit other forms of complex behavior. Fig.~\ref{Fig7}a-c illustrate the occurrence of intermittent chaos. As shown in Fig.~\ref{Fig7}a-c, as we increase \( b \) within the range \( [2, 8] \), the dynamics undergo abrupt transitions from periodic or period-2 behaviors to chaos. Subsequently, the dynamical behavior oscillates between chaotic, multi-periodic, and periodic oscillations (Fig.~\ref{Fig7}a-c). Moreover, the bifurcation diagrams in Fig.~\ref{Fig7}a-c correspond to the largest Lyapunov exponent as shown in Fig.~\ref{Fig7}d. Within the parameter (\( b \)) range \( [2, 8] \), the largest Lyapunov exponent exhibits changes in sign, further indicating chaotic behavior.
	
	To further confirm the chaotic dynamics, a sensitivity analysis is conducted by initializing the system with two closely spaced initial conditions and observing its dynamic evolution over time. As shown in Fig.~\ref{Fig8}a, black, red, and blue waves show the dynamic difference with respect to two close initial conditions, i.e., \( (x_{01},y_{01},z_{01}) = (1.1,1.1,1.1) \) and \( (x_{02},y_{02},z_{02}) = (1.1,1.1,1.1001) \). We observed that even a minuscule variation (0.001 in magnitude) in the initial conditions can lead to significant differences in the values of \( x, y, \) and \( z \) as time progresses. This illustrates the high sensitivity to initial conditions, indicating the presence of chaotic dynamics. In such cases, the points in the Poincare map (Fig.~\ref{Fig8}b) exhibit a disordered appearance, and at least one Lyapunov exponent must be positive (Fig.~\ref{Fig8}c).

\subsection{Critical properties of bifurcations: scaling and critical exponents}\label{sec:critical}	
	Beyond the identification of bifurcation routes to chaos, the critical properties at the onset of chaos, such as scaling laws and critical exponents, provide deep insights into the universal and system-specific features of the underlying nonlinear dynamics. In this section, we analyze these properties for both the period-doubling cascade and the homoclinic bifurcation route observed in system (\ref{eq1}).
	
	\subsubsection{Period-doubling cascade: Feigenbaum scaling and critical exponents}	
	The period-doubling cascade is characterized by the universal Feigenbaum scaling \cite{Feigenbaum1978,Feigenbaum1980b}. Let \(b_n\) denote the parameter value at which the \(n\)-th period-doubling bifurcation (period \(2^{n-1} \to 2^n\)) occurs. The sequence \(\{b_n\}\) converges geometrically to the accumulation point \(b_\infty\), with the Feigenbaum ratio \(\delta\) defined in Eq.~(\ref{Feigenbaum}): \(b_\infty-b_n=C\delta^{-n}\). From the refined thresholds \(b_1=4.04880\), \(b_2=4.32532\), \(b_3=4.38543\), \(b_4=4.39834\), \(b_5=4.40111\), and \(b_6=4.40171\), the successive ratios are \(4.6006\), \(4.6525\), \(4.6637\), and \(4.6681\), converging rapidly to \(\delta\). The accumulation point is \(b_\infty=4.401869\).
	
	Two different time scales must be distinguished. Near an individual flip \(b_n\), the relaxation time of the period-\(2^n\) orbit diverges as \(\tau\sim|b-b_n|^{-1}\), i.e. the normal-form exponent is \(\nu_{\rm loc}=1\). At the accumulation point, the period of the \(2^n\) orbit itself diverges as \(T_n\sim(b_\infty-b_n)^{-\nu_T}\), with \(\nu_T=\ln2/\ln\delta=0.4498\). The numerical thresholds give \(T_n/2^n\to0.75994\) and a log-log slope \(0.4507\), in agreement with \(\nu_T\).
	
\begin{figure*}[!ht]
		\centering
		\includegraphics[width=17cm]{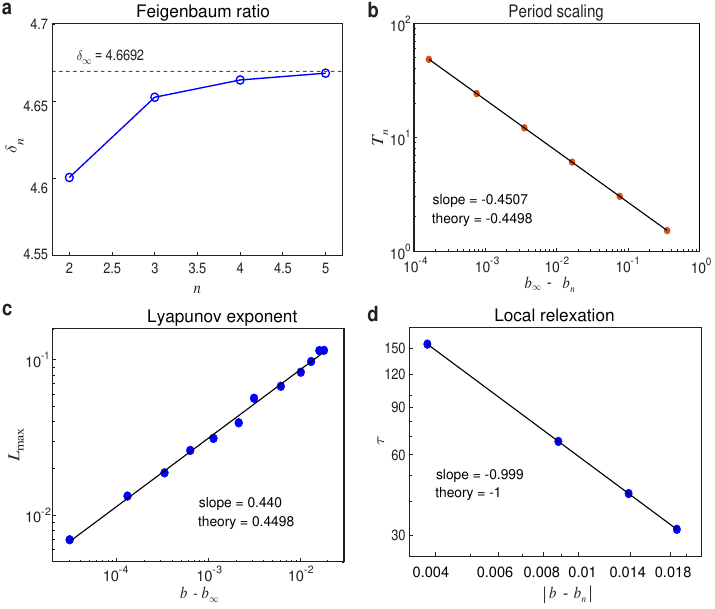}
		\caption{\label{Fig9} Critical exponents of the period-doubling cascade. (a) Successive Feigenbaum ratios \(\delta_n\); the dashed line is the universal value \(4.6692\). (b) Period \(T_n\) of the \(2^n\) orbit at the \(n\)-th flip versus \(b_\infty-b_n\); the fitted slope is \(-0.4507\), compared with \(-\ln2/\ln\delta=-0.4498\). (c) Maximal Lyapunov exponent versus \(b-b_\infty\); the fitted slope is \(0.440\), compared with \(0.4498\). (d) Local relaxation time \(\tau=1/|1+\mu|\) near the first flip; the fitted slope is \(-0.999\), compared with \(-1\). All lines are least-squares fits in log-log coordinates.}
	\end{figure*}

	Above \(b_\infty\), the maximal Lyapunov exponent vanishes as \(L_{\max}(b)\sim(b-b_\infty)^{\gamma}\). The renormalization prediction is \(\gamma=\ln2/\ln\delta=0.4498\). A numerical fit over \(4.4019\le b\le4.42\), excluding the periodic window near \(b=4.41\), gives \(\gamma=0.440\pm0.005\), consistent with this prediction. Fig.~\ref{Fig9} summarizes the four independent measurements. We emphasize that \(\nu_{\rm loc}=1\) and \(\nu_T=0.4498\) are distinct exponents: the former describes a single flip, the latter the accumulation point, and equating them would be incorrect. The derivations are collected in SM Sec.~\ref{app:critical-scaling}.
	
	\subsubsection{Homoclinic bifurcation: logarithmic scaling}
	
	For Shilnikov-type homoclinic bifurcations, the critical behavior is fundamentally different from the power-law scaling of period-doubling cascades. Let \(b_{\rm hom}\) be the critical parameter value at which the homoclinic orbit exists. Near \(b_{\rm hom}\), the period \(T\) of the limit cycle emerging from the homoclinic bifurcation diverges logarithmically:	
	\begin{equation}
		T(b) \sim -\frac{1}{h} \ln |b - b_{\rm hom}| + T_0,
		\label{T-log}
	\end{equation}	
	where \(h = |\lambda_1|\) is the absolute value of the negative real eigenvalue of the saddle-focus equilibrium, and \(T_0\) is a constant. This logarithmic divergence arises from the slow passage near the saddle-focus along the stable manifold, where the local dynamics is governed by \(d\Delta/dt = -h\Delta\), yielding \(\Delta \sim |b-b_{\rm hom}|\) and hence \(T \sim -\ln|b-b_{\rm hom}|/h\).
	
	This scaling law predicts that the period grows without bound as \(b\) approaches \(b_{\rm hom}\), with a rate determined by the saddle-focus eigenvalue \(h\). For the saddle-focus at \(b=1.9\) we have \(h=0.005995\), \(g=14.0016\), and \(f=28.503\); hence \(h\ll g\), the Shilnikov condition is well satisfied, and the predicted slope is \(1/h\simeq166.8\).
	
	We checked whether the stable orbit at \(b=1.9\) realizes this law. Its period is \(T=42.159\), and continuation in \(b\) gives a smooth maximum \(T=43.294\) near \(b=1.94\) (\textcolor{blue}{see Fig.~S3}); the period does not diverge. Therefore the stable object at \(b=1.9\) is a large-amplitude relaxation oscillation that shadows the saddle-focus, while the homoclinic orbit itself is a distinct unstable invariant set. The logarithmic law therefore describes a true homoclinic crossing rather than the observed relaxation orbit. Such a crossing has been located for the Lorenz-84 system by Capi\'nski and Wasieczko-Zaj\k{a}c \cite{Capinski2017}, albeit for a different parameter slice; it locates the homoclinic parameter to about \(10^{-9}\).
	
	\subsubsection{Comparison of critical properties}
	
	The distinct critical properties of the two bifurcation routes are summarized in Table~\ref{tab:critical}. The period-doubling cascade exhibits universal power-law scaling governed by the Feigenbaum constants, while the homoclinic bifurcation exhibits non-universal logarithmic scaling determined by the local saddle-focus eigenvalues. This dichotomy reflects the fundamentally different mechanisms: period-doubling is a local instability of periodic orbits, while homoclinic bifurcation is a global reinjection process near a saddle-focus equilibrium.

	\begin{table}[!ht]
		\centering
		\small
		\caption{Comparison of critical properties.}
		\label{tab:critical}
		\begin{tabular}{@{}l p{6.4cm} p{6.4cm}@{}}
			\toprule
			\textbf{Property} & \textbf{Period-doubling} & \textbf{Homoclinic (Shilnikov)} \\
			\midrule
			Parameter sequence 
			& Geometric: \(b_n\to b_\infty\) with ratio \(\delta\) 
			& No universal sequence \\
			Local scaling 
			& Flip normal form: \(\tau\sim|b-b_n|^{-1}\), \(\nu_{\rm loc}=1\) 
			& --- \\
			Accumulation scaling 
			& \(T_n\sim(b_\infty-b_n)^{-\nu_T}\), \(\nu_T=\ln2/\ln\delta=0.4498\) 
			& \(T\sim h^{-1}\ln(1/|\mu|)+T_0\) \\
			Lyapunov exponent 
			& \(L_{\max}\sim(b-b_\infty)^{\gamma}\), \(\gamma=0.4498\) 
			& No power law \\
			Universality 
			& Universal (Feigenbaum class) 
			& Non-universal (depends on \(h/g\)) \\
			Numerical check 
			& \(\delta=4.668\), \(\nu_T=0.451\), \(\gamma=0.440\) 
			& \(b=1.9\) is not homoclinic; not fitted \\
			Mechanism 
			& Local flip instability of periodic orbits 
			& Global reinjection near a saddle-focus \\
			\bottomrule
		\end{tabular}
	\end{table}%

    \subsection{Reservoir prediction of the chaotic regime}\label{sec:ml}

\begin{figure*}[!ht]
        \centering
        \includegraphics[width=17cm]{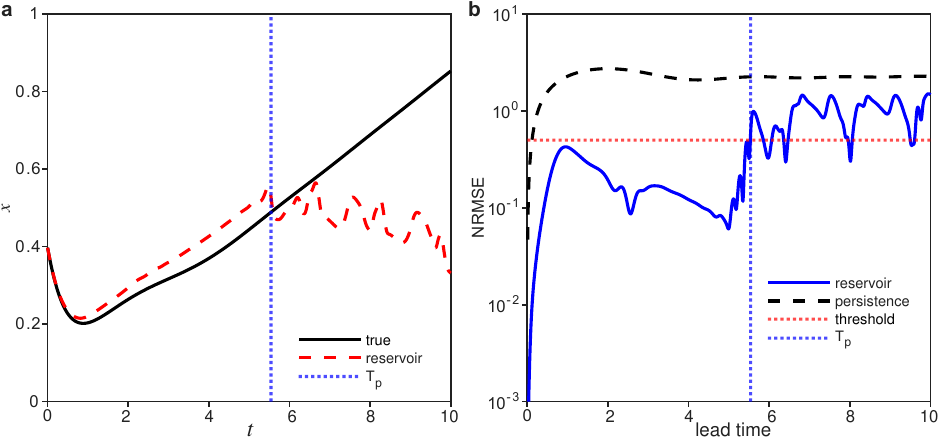}
        \caption{Reservoir prediction of the Lorenz-84 chaotic regime at \(b=4.9\). (a) True trajectory (black) and closed-loop reservoir prediction (red dashed) for the \(x\) variable; the vertical dotted line marks the valid prediction time \(T_p\). (b) Normalized RMSE versus lead time for the reservoir (blue), a persistence baseline (black dashed), and the \(0.5\) threshold (red dotted). The reservoir is trained on \(70\%\) of the generated states and tested on the remaining \(30\%\); the training and test states are generated by the model.}
        \label{FigML}
    \end{figure*}

    As a proof-of-concept test of whether the model trajectories are learnable by a generic recurrent machine-learning method, we train a reservoir computer \cite{ScullyJ2021,YuHuang2025} on trajectories generated at \(b=4.9\). The reservoir has \(N=600\) units, spectral radius \(0.95\), leak rate \(0.5\), and input scaling \(0.3\); the output weights are obtained by ridge regression with regularization \(10^{-6}\). We use \(70\%\) of the \(5.5\times10^4\) generated states for training and the remaining \(30\%\) for testing. On the test set, the one-step normalized root-mean-square error (NRMSE) is \(5.0\times10^{-4}\). In closed-loop prediction, the trajectory remains accurate up to \(T_p=5.54\) time units, defined by the first time the NRMSE exceeds \(0.5\), compared with \(0.12\) time units for a persistence baseline (Fig.~\ref{FigML}).

    The prediction horizon is short in absolute terms, as expected for a chaotic system, but it is more than forty times longer than persistence and is obtained without any equation knowledge beyond the training trajectory. This confirms that the reservoir captures the local dynamics rather than merely interpolating the training set. It also shows the limits: once the error reaches the scale of the attractor, the prediction rapidly loses the phase and amplitude of the true orbit. The exercise is a controlled, model-based benchmark for the data-facing workflow discussed in Sec.~\ref{Discussion}.

    \subsection{Hybrid physics-informed feed-forward network}\label{sec:pifnn}

    To test whether a deeper model can improve on the reservoir baseline, we train a hybrid physics-informed feed-forward network (PI-FNN) \cite{Raissi2019}. The network maps the normalized state to its time derivative and is integrated with a fourth-order Runge-Kutta step. Training uses 10-step windows, a one-step teacher-forced state loss, a five-step closed-loop rollout loss, and an optional Lorenz-84 residual with physics weight \(w_{\mathrm{ph}}\); \(w_{\mathrm{ph}}=0\) is the data-only baseline. The network has three hidden layers of 128 units, is trained for 40 epochs with Adam, and uses the same \(70\%/30\%\) train-test split as the reservoir. We compare \(w_{\mathrm{ph}}=0\) and \(0.1\) over 20 independent random seeds; all values below are mean \(\pm\) standard deviation.
    
    Across the 20 seeds, \(w_{\mathrm{ph}}=0\) gives \(T_{10}=0.489\pm0.284\) and \(\mathrm{VPT}_{50}=22.27\pm5.12\), while \(w_{\mathrm{ph}}=0.1\) gives \(T_{10}=0.502\pm0.322\) and \(\mathrm{VPT}_{50}=23.61\pm5.17\). The paired difference in \(\mathrm{VPT}_{50}\) is \(1.34\) time units (95\% CI \(0.68\)--\(2.00\); about \(6.0\%\)), whereas the paired difference in \(T_{10}\) is \(0.013\) (95\% CI \(-0.050\)-\(0.075\)) and is not significant. The seed-to-seed coefficient of variation is \(58\)-\(64\%\) for \(T_{10}\) and \(22\)-\(23\%\) for \(\mathrm{VPT}_{50}\), so a single training run is not sufficient: the physics term produces a modest but statistically significant long-horizon gain, not a short-time gain. Under the same normalized-RMSE criterion, the mean PI-FNN value \(\mathrm{VPT}_{50}=23.61\) is much longer than the \(5.54\) of the reservoir baseline in Sec.~\ref{sec:ml}. The persistence baseline is \(T_{10}=0.02\) and \(\mathrm{VPT}_{50}=0.06\), so both learned models are far beyond persistence.

    \begin{figure*}[!ht]
        \centering
        \includegraphics[width=17cm]{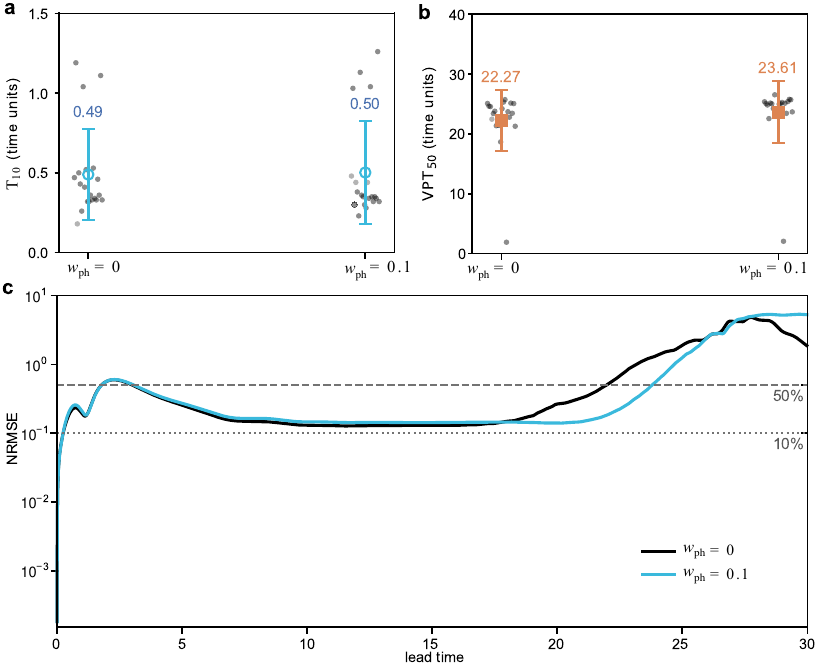}
        \caption{Hybrid physics-informed feed-forward network for the Lorenz-84 chaotic regime at \(b=4.9\), evaluated over 20 independent random seeds. (a) Mean \(10\%\) horizon \(T_{10}\) with standard-deviation error bars; gray points are individual seeds. (b) Mean \(50\%\) horizon \(\mathrm{VPT}_{50}\) with standard-deviation error bars; gray points are individual seeds. (c) Mean closed-loop normalized RMSE versus lead time for  \(w_{\mathrm{ph}}=0\) and \(0.1\); horizontal lines mark the \(10\%\) and \(50\%\) thresholds. All models are trained for 40 epochs on \(70\%\) of the model-generated states and tested on the remaining \(30\%\).}
        \label{FigPI}
    \end{figure*}

    \section{Discussion }\label{Discussion}

    Low-dimensional atmospheric circulation models have emerged as useful test beds for nonlinear atmospheric dynamics because they retain chaotic behavior, bifurcation phenomena, and attractor properties while remaining amenable to systematic analysis \cite{NicolisC1995,BroerH2002,MasollerC1992,FangfangZhang2024,YongjianLiu2019,RamapuraNPremakumari2022,FuchenZhangi2016}. Within this setting, the central result of the present work is that the Lorenz-84 model organizes three distinct routes to chaos within a common quantitative and topological description. The period-doubling cascade is a local instability of periodic orbits and obeys Feigenbaum scaling; the homoclinic-type bursting is organized by a saddle-focus and its global reinjection; and the torus-to-M\"obius-to-torus evolution reflects a change in the dominant Lyapunov bundle. Read together, these results show that local bifurcation exponents, global reinjection geometry, and the topology of invariant tori are complementary coordinates of the same transition, rather than unrelated diagnostics.

    The contrast between the two bifurcation routes is especially informative. The cascade yields \(\delta=4.668\), \(\nu_T=0.451\), \(\gamma=0.440\), and \(\nu_{\mathrm{loc}}=0.999\), all consistent with the renormalization predictions. The saddle-focus route yields the logarithmic period law, whose slope is set by the absolute value \(h\) of the stable eigenvalue. The stable orbit at \(b=1.9\) (\(T\simeq42.16\)) is a relaxation oscillation that shadows the saddle-focus; its period varies smoothly and does not diverge. This identifies the observed long-period state as a relaxation orbit rather than a homoclinic orbit, and it shows that the logarithmic law applies to the true homoclinic crossing. Poincar\'e sections and the Lyapunov-bundle analysis complete the picture by placing the topological change on the same footing as the local bifurcations.

    These findings connect to recent work on abrupt transitions in complex systems. Early-warning indicators based on critical slowing down have been used to forecast bifurcation points in continuous chaotic systems \cite{Rajagopal2026}; slow passage through a saddle-focus has been linked to bursting and relaxation oscillations in oscillatory systems \cite{PercMarhl2004}; and exceptional points can reorganize the relaxation before a Hopf bifurcation \cite{Bolhasani2026}. The period-doubling exponents reported here provide a quantitative counterpart to such indicators, while the torus-to-M\"obius evolution provides a topological diagnostic that is not captured by a single scalar observable. In this sense, the local bifurcation analysis, the quantitative scaling, and the global topological description reinforce one another and form a coherent diagnostic hierarchy.
    
    Beyond climate, the interplay between local organizing mechanisms and global organization also appears in ecological communities. Pairwise encounters and intraspecific interference can self-organize coexistence \cite{Kang2024eLife,Kang2024CSF}; higher-order interactions reshape species-abundance distributions \cite{Kang2026CSF}; and interspecific information use provides an additional coexistence mechanism \cite{Tao2026CSF}. A homoclinic route to chaos has also been identified in omnivore communities \cite{Niu2026CTP}, which is an ecological example of a homoclinic route closely related to the Shilnikov-type mechanism analyzed here. These examples suggest that the diagnostic hierarchy developed here, local bifurcation exponents, global reinjection geometry, and topological organization can be transferred to other complex systems, while the specific mechanisms and parameter values remain system-dependent.

    The model also provides a practical template for connecting these diagnostics to reanalysis and machine learning. Effective Lorenz-84 variables can be constructed from ERA5 by projecting zonal-mean winds and the amplitudes of the dominant wave onto the model basis \cite{Hersbach2020}. The projection requires choices of latitude-height band, wave truncation, averaging window, and time scale, and the effective parameters should be fitted rather than assumed. Once such a data-constrained trajectory is available, the diagnostics become directly testable: whether a period-doubling-like cascade in the projected amplitudes follows the Feigenbaum ratio and the \(\nu_T,\gamma,\nu_{\mathrm{loc}}\) scaling reported here; whether a change in torus topology precedes a regime transition; and whether the Lyapunov and topological indicators add predictive skill beyond variance or autocorrelation. Machine learning can then use these indicators as interpretable features for compression, forecasting, and early-warning classification \cite{Reichstein2019,ScullyJ2021,Scheffer2009,Rajagopal2026}. The reservoir experiment in Sec.~\ref{sec:ml} and the PI-FNN in Sec.~\ref{sec:pifnn} provide controlled benchmarks for this pipeline: the reservoir learns the short-time dynamics with \(T_p=5.54\) time units against \(0.12\) for persistence, while the physics-informed network raises the \(50\%\) horizon from \(22.27\pm5.12\) to \(23.61\pm5.17\) time units (about \(6\%\)) and leaves the \(10\%\) horizon statistically unchanged. These results show that the model trajectories are learnable and that physics constraints improve long-horizon phase coherence, while the finite horizon remains the expected signature of chaos that makes interpretable early warning necessary.

    Together, these results provide a quantitative and topological language for regime changes in low-order climate models. The Feigenbaum exponents, the saddle-focus mechanism, and the torus-to-M\"obius transition form a hierarchy of diagnostics that can be carried from idealized models to reanalysis-derived amplitudes and machine-learning early warning. As climate records lengthen and data-driven models become more capable, such physics-constrained diagnostics offer a practical way to distinguish local from global transitions and to design interpretable indicators of abrupt change in atmospheric circulation.

    \section{Conclusion}\label{Conclusion}
    We have examined three distinct routes to chaos in a low-order atmospheric circulation model: homoclinic-type bursting, a period-doubling cascade, and intermittent chaos. The system displays pronounced parameter sensitivity, with abrupt transitions among periodic, quasi-periodic, and chaotic regimes; in the chaotic regimes, the Lyapunov spectrum comprises a positive largest exponent, a near-zero neutral exponent associated with the flow, and a negative contracting exponent. The period-doubling cascade is quantitatively characterized by the Feigenbaum ratio \(\delta=4.668\) and by the critical exponents \(\nu_T=0.451\), \(\gamma=0.440\), and \(\nu_{\mathrm{loc}}=0.999\), in agreement with the renormalization predictions \(\nu_T=\ln2/\ln\delta\simeq0.4498\), \(\gamma=\ln2/\ln\delta\simeq0.4498\), and \(\nu_{\mathrm{loc}}=1\). The Shil'nikov saddle-focus provides a natural organizing center for the bursting route, and a Pad\'e-based construction of the associated homoclinic orbit is outlined. The long-period oscillation observed at \(b=1.9\) (\(T\simeq42.16\)), however, is a relaxation oscillation that shadows the saddle-focus rather than the homoclinic orbit itself. This distinction clarifies why the logarithmic law should be tested at a true homoclinic crossing. Poincar\'e sections and Lyapunov-bundle arguments provide a consistent description of a torus-to-M\"obius-to-torus topological transition, which places the global organization of the attractor on the same footing as the local bifurcations. These results indicate that bifurcation scaling and topological diagnostics can be combined to distinguish routes to chaos in low-order climate models, and they suggest that changes in invariant-torus topology may provide early-warning signatures of regime transitions. Projecting reanalysis fields onto the model's zonal-wind and wave amplitudes, and combining the resulting exponents and topological indicators with physics-informed machine learning, offers a practical route to test these ideas beyond the idealized model, while extending the framework to higher-dimensional and stochastically forced circulation models remains a natural next step.

    \section*{Acknowledgments}
    The author thanks Fan Zhong for helpful discussions. This study was funded by the Research Initiation Special Project of Guilin Medical University (20501026045).

    \section*{Author contributions}
    J.K. conceived the project and planned the study, supervised the study, carried out the theoretical analysis and numerical simulations, analyzed the simulation results, and wrote the paper.

    \section*{Competing interests}
    The author declares that they have no known competing financial interests or personal relationships that could have appeared to influence the work reported in this paper.

    \section*{Data and code availability}
    The simulation code supporting the findings of this study is available from the author upon reasonable request.

    \newpage
    \appendix
    \section*{Supplementary Materials}                
    \renewcommand{\thesection}{\arabic{section}}
    \setcounter{section}{0}             
    \renewcommand{\theequation}{S\arabic{equation}}
    \setcounter{equation}{0}
    \setcounter{figure}{0}    
    \renewcommand\thefigure{S\arabic{figure}}

    \section{Local asymptotic stability analysis of the system}\label{Appendix1}
    Here, by setting \( \dot{x}=0, \dot{y}=0, \dot{z}=0 \), it is obtained that the fixed point \( E^{*}(x^{*},y^{*},z^{*}) \) of system (\ref{eq1}) satisfies the following equation:
    \begin{equation}
        \begin{cases}
            (a_{1}-ax^{*})(1-2x^{*}+(1+b^{2})x^{*2})-G^{2}=0, \\
            y^{*}=\dfrac{(1-x^{*})G}{1-2x^{*}+(1+b^{2})x^{*2}}, \\
            z^{*}=\dfrac{bx^{*}G}{1-2x^{*}+(1+b^{2})x^{*2}}.  
        \end{cases}
        \label{fixed-point}
    \end{equation}
    Next, the Jacobian matrix and Routh-Hurwitz criterion are used to discuss the local asymptotic stability of system (\ref{eq1}) at the fixed point \( E^{*}\). The Jacobian matrix of system (\ref{eq1}) at \( E^{*}\) is:
    \begin{equation}    
        J(E^{*})=\left( \dfrac{\partial f_{k}}{\partial x_{j}}\right)_{E^{*}}, (k,j=1,2,3).
        \label{Jacobian}
    \end{equation}
    The eigenequation corresponding to the Jacobian matrix \( J(E^{*}) \) can be written as:
    \begin{equation}    
        \lambda^{3}+\sigma_{2}\lambda^{2}+\sigma_{1}\lambda+\sigma_{0}=0
        \label{eigenequation}
    \end{equation}
    where
    \begin{align}
        \sigma_{2} &= a-2x^{*}+2, \\
        \sigma_{1} &= 2a(1-x^{*})+2\left(y^{*2}+z^{*2}\right)+(x^{*}-1)^2+b^{2}x^{*2}, \\
        \sigma_{0} &= -a\left[(x^{*}-1)^2+b^{2}x^{*2}\right]
        +2\left[(1+b^{2})x^{*}-1\right]\left(y^{*2}+z^{*2}\right).
    \end{align}

    Definition:
    \begin{equation}    
        \Delta_{1}=\sigma_{2},~\Delta_{2}=\sigma_{1}\sigma_{2}-\sigma_{0},~\Delta_{3}=\sigma_{0}\Delta_{2}.
        \label{Routh-Hurwitz}
    \end{equation}

    According to the Routh-Hurwitz criterion, if the conditions \( \Delta_{1}>0,~\Delta_{2}>0 \) and \( \Delta_{3}>0 \) are met simultaneously, then system (\ref{eq1}) is locally asymptotically stable at the fixed point \( E^{*}\). Otherwise, \( E^{*}\) is unstable.

    \section{Formal construction of Shilnikov-type homoclinic orbits}\label{homoclinic orbital}
        
        In this appendix, we develop a formal analytical framework for constructing the Shilnikov-type homoclinic orbits of system (\ref{eq1}), following the method developed by Feng et al. \cite{Feng2013}. The construction is formal: it shows how the matching system is organized, but it is not used here to extract a numerical value of the homoclinic parameter. This method incorporates three essential ingredients: (i) the series expansions of the one-dimensional (stable) and two-dimensional (unstable) manifolds at the saddle-focus equilibrium; (ii) the Taylor series expansion of the solution in the neighborhood of \(t=0\); and (iii) the Padé approximant technique for global matching to eliminate the non-intersection problem of the three trajectories.
        
        \subsection{System translation and linearization}
        
        Since the fixed point of system (\ref{eq1}) is \( E^{*}(x^{*},y^{*},z^{*}) \), we introduce a linear transformation \( u = x - x^{*} \), \( v = y - y^{*} \), \( w = z - z^{*} \) to translate the fixed point to the origin \( (0, 0, 0) \). The translated system is:
        \begin{equation}
            \begin{cases}
                \dot{u}=-au-v^{2}-w^{2}-2z^{*}w-2y^{*}v,\\
                \dot{v}=uv-buw+c_{1}v-bx^{*}w+c_{2}u,\\
                \dot{w}=buv+uw+bx^{*}v+c_{1}w+c_{3}u,
            \end{cases}
            \label{translated-system}
        \end{equation}
        where \( c_{1}=x^{*}-1 \), \( c_{2}=y^{*}-bz^{*} \) and \( c_{3}=by^{*}+z^{*} \) are constants.
        
        The Jacobian matrix of system (\ref{translated-system}) at the origin is:
        \begin{equation}
            A=\begin{bmatrix}
                -a & -2y^{*} & -2z^{*} \\
                c_{2} & c_{1} & -b x^{*} \\
                c_{3} & b x^{*} & c_{1}
            \end{bmatrix}.
            \label{jacobian-origin}
        \end{equation}
        
        For the Shilnikov-type homoclinic orbit, the matrix \(A\) must have one real eigenvalue and a pair of complex conjugate eigenvalues:
        \begin{equation}
            \lambda_1=-h,\qquad \lambda_{2,3}=g\pm if,
            \label{eigenvalues-shilnikov}
        \end{equation}
        with \(h>0\), \(g>0\), \(f>0\). This ensures that the origin is a saddle-focus equilibrium point.
        
        \subsection{Series expansions of the stable and unstable manifolds}
        
        \subsubsection{One-dimensional stable manifold (\(t\to +\infty\))}
        
        Corresponding to the negative real eigenvalue \(\lambda_1=-h\), the one-dimensional stable manifold is expressed as:
        \begin{equation}
            \begin{cases}
                u^{[+]}(t)=\sum_{k=0}^{n} a_k e^{k\lambda_1 t},\\
                v^{[+]}(t)=\sum_{k=0}^{n} b_k e^{k\lambda_1 t},\\
                w^{[+]}(t)=\sum_{k=0}^{n} c_k e^{k\lambda_1 t},\qquad (t\to +\infty),
            \end{cases}
            \label{1D-manifold}
        \end{equation}
        where \(a_k\), \(b_k\), \(c_k\) are undetermined coefficients with \(a_0=b_0=c_0=0\).
        
        Substituting (\ref{1D-manifold}) into (\ref{translated-system}) and comparing the coefficients of \(e^{k\lambda_1 t}\) (\(k\ge 1\)), we obtain the recursive relations:
        \begin{equation}
            \begin{cases}
                k\lambda_1 a_k = -2y^{*}b_k-2z^{*}c_k-\sum_{j=1}^{k-1} b_j b_{k-j}-\sum_{j=1}^{k-1} c_j c_{k-j},\\[6pt]
                k\lambda_1 b_k = c_2 a_k+c_1 b_k-b x^{*}c_k+\sum_{j=1}^{k-1} a_j b_{k-j}-b\sum_{j=1}^{k-1} a_j c_{k-j},\\[6pt]
                k\lambda_1 c_k = c_3 a_k+b x^{*}b_k+c_1 c_k+b\sum_{j=1}^{k-1} a_j b_{k-j}+\sum_{j=1}^{k-1} a_j c_{k-j}.
            \end{cases}
            \label{1D-recursive}
        \end{equation}
        
        For \(k=1\), equation (\ref{1D-recursive}) gives the eigenvector condition:
        \begin{equation}
            (\lambda_1 I-A)\begin{bmatrix}a_1\\ b_1\\ c_1\end{bmatrix}=0.
            \label{eigen-1D}
        \end{equation}
        Taking \(a_1\) as a free parameter (denoted as \(\alpha\)), we have
        \begin{equation}
            b_1=\eta_1 a_1,\qquad c_1=\zeta_1 a_1,
            \label{1D-first}
        \end{equation}
        where \(\eta_1\) and \(\zeta_1\) are determined from (\ref{eigen-1D}). For \(k\ge 2\), the coefficients \(a_k\), \(b_k\), \(c_k\) are uniquely determined by the lower-order coefficients through (\ref{1D-recursive}).
        
        \subsubsection{Two-dimensional unstable manifold (\(t\to -\infty\))}
        
        Corresponding to the complex conjugate eigenvalues \(\lambda_2=g+if\) and \(\lambda_3=g-if\), the two-dimensional unstable manifold is expressed as:
        \begin{equation}
            \begin{cases}
                u^{[-]}(t)=\sum_{k=0}^{n}\sum_{j=0}^{n-k} a_{k,j} e^{(k\lambda_2+j\lambda_3)t},\\[6pt]
                v^{[-]}(t)=\sum_{k=0}^{n}\sum_{j=0}^{n-k} b_{k,j} e^{(k\lambda_2+j\lambda_3)t},\\[6pt]
                w^{[-]}(t)=\sum_{k=0}^{n}\sum_{j=0}^{n-k} c_{k,j} e^{(k\lambda_2+j\lambda_3)t},\qquad (t\to -\infty),
            \end{cases}
            \label{2D-manifold}
        \end{equation}
        where \(a_{k,j}\), \(b_{k,j}\), \(c_{k,j}\) are undetermined coefficients with \(a_{0,0}=b_{0,0}=c_{0,0}=0\).
        
        Substituting (\ref{2D-manifold}) into (\ref{translated-system}) and comparing the coefficients of \(e^{(k\lambda_2+j\lambda_3)t}\), we obtain the recursive relations. For \((k,j)=(1,0)\) and \((0,1)\):
        \begin{equation}
            (\lambda_2 I-A)\begin{bmatrix}a_{1,0}\\ b_{1,0}\\ c_{1,0}\end{bmatrix}=0,\qquad
            (\lambda_3 I-A)\begin{bmatrix}a_{0,1}\\ b_{0,1}\\ c_{0,1}\end{bmatrix}=0.
            \label{eigen-2D}
        \end{equation}
        Taking \(a_{1,0}=\beta\) as a complex free parameter, we have
        \begin{equation}
            b_{1,0}=\eta_2 \beta,\qquad c_{1,0}=\zeta_2 \beta,\qquad
            b_{0,1}=\bar{\eta}_2 \bar{\beta},\qquad c_{0,1}=\bar{\zeta}_2 \bar{\beta},
            \label{2D-first}
        \end{equation}
        where \(\eta_2\) and \(\zeta_2\) are determined from (\ref{eigen-2D}). For \(k+j\ge 2\), the coefficients are determined recursively.
        
        \subsection{Power series expansion in the neighborhood of \(t=0\)}
        
        Since the homoclinic solution is analytic near \(t=0\), we expand it as a Taylor series:
        \begin{equation}
            \begin{cases}
                u^{[0]}(t)=\sum_{k=0}^{n} U_k t^k,\\
                v^{[0]}(t)=\sum_{k=0}^{n} V_k t^k,\\
                w^{[0]}(t)=\sum_{k=0}^{n} W_k t^k,\qquad (t\to \pm 0),
            \end{cases}
            \label{taylor-expansion}
        \end{equation}
        where \(U_k\), \(V_k\), \(W_k\) are coefficients to be determined. Due to the autonomy of the system, we choose the initial condition at \(t=0\) as
        \begin{equation}
            U_0=x_0,\qquad V_0=y_0,\qquad W_0=0,
            \label{initial-conditions}
        \end{equation}
        where \(x_0\) and \(y_0\) are unknown initial values.
        
        Substituting (\ref{taylor-expansion}) into (\ref{translated-system}) and comparing the coefficients of \(t^k\), we obtain the recursive relations:
        \begin{equation}
            \begin{cases}
                (k+1)U_{k+1} = -a U_k-2y^{*}V_k-2z^{*}W_k-\sum_{i=0}^{k} V_i V_{k-i}-\sum_{i=0}^{k} W_i W_{k-i},\\[6pt]
                (k+1)V_{k+1} = c_2 U_k+c_1 V_k-b x^{*}W_k+\sum_{i=0}^{k} U_i V_{k-i}-b\sum_{i=0}^{k} U_i W_{k-i},\\[6pt]
                (k+1)W_{k+1} = c_3 U_k+b x^{*}V_k+c_1 W_k+b\sum_{i=0}^{k} U_i V_{k-i}+\sum_{i=0}^{k} U_i W_{k-i}.
            \end{cases}
            \label{taylor-recursive}
        \end{equation}
        
        Thus, all coefficients \(U_k\), \(V_k\), \(W_k\) can be expressed as functions of \(x_0\) and \(y_0\):
        \begin{equation}
            U_k=U_k(x_0,y_0),\qquad V_k=V_k(x_0,y_0),\qquad W_k=W_k(x_0,y_0).
            \label{coefficients-functions}
        \end{equation}
        
        \subsection{Padé approximant and global matching}
        
        The key innovation of Feng et al. \cite{Feng2013} is to rewrite the manifold expansions (\ref{1D-manifold}) and (\ref{2D-manifold}) in the form of Padé-type approximants, expand them in Taylor series near \(t=0\), and match them term-by-term with the Taylor expansion (\ref{taylor-expansion}).
        
        \subsubsection{Padé approximant for the one-dimensional manifold}
        
        In the form used here, the exponential sum is expanded about \(t=0\) as
        \begin{equation}
            u^{[+]}(t)\approx a_0+\sum_{k=1}^{n}a_k\sum_{q=0}^{n-1}\frac{(k\lambda_1 t)^q}{q!},
            \label{pade-1D}
        \end{equation}
        and the Taylor coefficients are matched to those of \(u^{[0]}(t)\). The resulting Vandermonde system is
        \begin{equation}
            \begin{bmatrix}
                a_1\\ a_2\\ \vdots\\ a_n
            \end{bmatrix}
            =
            \begin{bmatrix}
                1 & 1 & \cdots & 1\\
                \lambda_1 & 2\lambda_1 & \cdots & n\lambda_1\\
                \vdots & \vdots & \ddots & \vdots\\
                \lambda_1^{n-1} & (2\lambda_1)^{n-1} & \cdots & (n\lambda_1)^{n-1}
            \end{bmatrix}^{-1}
            \begin{bmatrix}
                U_0\\ 1!\,U_1\\ \vdots\\ (n-1)!\,U_{n-1}
            \end{bmatrix}.
            \label{pade-1D-matrix}
        \end{equation}
        
        Similarly, for \(v^{[+]}(t)\) and \(w^{[+]}(t)\), we obtain:
        \begin{equation}
            \begin{bmatrix}
                b_1\\ b_2\\ \vdots\\ b_n
            \end{bmatrix}
            =
            \begin{bmatrix}
                1 & 1 & \cdots & 1\\
                \lambda_1 & 2\lambda_1 & \cdots & n\lambda_1\\
                \vdots & \vdots & \ddots & \vdots\\
                \lambda_1^{n-1} & (2\lambda_1)^{n-1} & \cdots & (n\lambda_1)^{n-1}
            \end{bmatrix}^{-1}
            \begin{bmatrix}
                V_0\\ 1!\,V_1\\ \vdots\\ (n-1)!\,V_{n-1}
            \end{bmatrix},
            \label{pade-1D-matrix-v}
        \end{equation}
        and
        \begin{equation}
            \begin{bmatrix}
                c_1\\ c_2\\ \vdots\\ c_n
            \end{bmatrix}
            =
            \begin{bmatrix}
                1 & 1 & \cdots & 1\\
                \lambda_1 & 2\lambda_1 & \cdots & n\lambda_1\\
                \vdots & \vdots & \ddots & \vdots\\
                \lambda_1^{n-1} & (2\lambda_1)^{n-1} & \cdots & (n\lambda_1)^{n-1}
            \end{bmatrix}^{-1}
            \begin{bmatrix}
                W_0\\ 1!\,W_1\\ \vdots\\ (n-1)!\,W_{n-1}
            \end{bmatrix}.
            \label{pade-1D-matrix-w}
        \end{equation}
        
        \subsubsection{Padé approximant for the two-dimensional manifold}
        
        For \(u^{[-]}(t)\), the corresponding expansion is
        \begin{equation}
            u^{[-]}(t)\approx a_{0,0}+\sum_{\substack{k,j\ge0\\1\le k+j\le n}}a_{k,j}\sum_{q=0}^{n-1}\frac{\big((k\lambda_2+j\lambda_3)t\big)^q}{q!},
            \label{pade-2D}
        \end{equation}
        and the Taylor coefficients are matched to those of \(u^{[0]}(t)\). The resulting linear system is
        \begin{equation}
            \begin{bmatrix}
                a_{1,0} & \cdots & a_{n,0} & a_{0,1} & \cdots & a_{0,n} &
                \left\{a_{k,j}\right\}_{k,j\ge1,\ k+j\le n}
            \end{bmatrix}^{T}
            =
            \begin{bmatrix}
                A & B & C
            \end{bmatrix}^{-1}
            \begin{bmatrix}
                U_0\\ 1!\,U_1\\ \vdots\\ (s-1)!\,U_{s-1}
            \end{bmatrix},
            \label{pade-2D-matrix}
        \end{equation}
        where \(s=n(n+3)/2\),
        \begin{equation}
            A=\begin{bmatrix}
                1 & 1 & \cdots & 1\\
                \lambda_2 & 2\lambda_2 & \cdots & n\lambda_2\\
                \vdots & \vdots & \ddots & \vdots\\
                \lambda_2^{s-1} & (2\lambda_2)^{s-1} & \cdots & (n\lambda_2)^{s-1}
            \end{bmatrix}_{s\times n},
            \label{matrix-A}
        \end{equation}
        \begin{equation}
            B=\begin{bmatrix}
                1 & 1 & \cdots & 1\\
                \lambda_3 & 2\lambda_3 & \cdots & n\lambda_3\\
                \vdots & \vdots & \ddots & \vdots\\
                \lambda_3^{s-1} & (2\lambda_3)^{s-1} & \cdots & (n\lambda_3)^{s-1}
            \end{bmatrix}_{s\times n},
            \label{matrix-B}
        \end{equation}
        \begin{equation}
            C=\left[(k\lambda_2+j\lambda_3)^{p}\right]_{
                \substack{p=0,\ldots,s-1\\ k,j\ge1,\ k+j\le n}},
            \qquad \dim C=s\times\frac{n(n-1)}{2}.
            \label{matrix-C}
        \end{equation}
        
        Similarly, for \(v^{[-]}(t)\) and \(w^{[-]}(t)\), we have:
        \begin{equation}
            \begin{bmatrix}
                b_{1,0}\\ b_{2,0}\\ \vdots\\ b_{n,0}\\ b_{0,1}\\ b_{0,2}\\ \vdots\\ b_{0,n}\\ b_{1,1}\\ b_{1,2}\\ b_{2,1}\\ \vdots\\ b_{n-1,1}
            \end{bmatrix}
            =
            \begin{bmatrix}
                A & B & C
            \end{bmatrix}^{-1}
            \begin{bmatrix}
                V_0\\ 1!\,V_1\\ \vdots\\ (s-1)!\,V_{s-1}
            \end{bmatrix},
            \label{pade-2D-matrix-v}
        \end{equation}
        and
        \begin{equation}
            \begin{bmatrix}
                c_{1,0}\\ c_{2,0}\\ \vdots\\ c_{n,0}\\ c_{0,1}\\ c_{0,2}\\ \vdots\\ c_{0,n}\\ c_{1,1}\\ c_{1,2}\\ c_{2,1}\\ \vdots\\ c_{n-1,1}
            \end{bmatrix}
            =
            \begin{bmatrix}
                A & B & C
            \end{bmatrix}^{-1}
            \begin{bmatrix}
                W_0\\ 1!\,W_1\\ \vdots\\ (s-1)!\,W_{s-1}
            \end{bmatrix}.
            \label{pade-2D-matrix-w}
        \end{equation}
        
        \subsection{Leading-order matching conditions}
        
        Considering the leading-order terms in the approximants and the local expansions, and substituting them back into the original equation, we obtain the following matching conditions as \(t\to\pm\infty\):
        \begin{equation}
            \lambda_1 a_1 - b_1 = 0,\qquad
            \lambda_2 a_{1,0} - b_{1,0} = 0,\qquad
            \lambda_3 a_{0,1} - b_{0,1} = 0.
            \label{leading-matching}
        \end{equation}
        These conditions are automatically satisfied by (\ref{eigen-1D}) and (\ref{eigen-2D}); they are consistency conditions, not equations that determine the bifurcation parameter.

        The actual matching must therefore be imposed at order \(n\), using the full exponential sums rather than only their leading terms. This produces more equations than the three unknowns \((x_0,y_0,b)\); the overdetermined system is solved in the least-squares sense (or by Newton iteration on a selected subset). The matrix equations above are schematic representations of the linear systems for the coefficients; the explicit construction and its numerical implementation are given by Feng et al. \cite{Feng2013}.
        
        \subsection{Conditional solution for the bifurcation parameter and initial point}
        
        Combining the recursive relations (\ref{1D-recursive}), (\ref{taylor-recursive}), the matrix equations (\ref{pade-1D-matrix}), (\ref{pade-1D-matrix-v}), (\ref{pade-1D-matrix-w}), (\ref{pade-2D-matrix}), (\ref{pade-2D-matrix-v}), (\ref{pade-2D-matrix-w}), and the connection conditions at \(t=0\):
        \begin{equation}
            \begin{cases}
                u^{[+]}(0)=u^{[-]}(0)=U_0=x_0,\\
                v^{[+]}(0)=v^{[-]}(0)=V_0=y_0,\\
                w^{[+]}(0)=w^{[-]}(0)=W_0=0,
            \end{cases}
            \label{connection-conditions}
        \end{equation}
        we obtain an algebraic system for the unknowns \(x_0\), \(y_0\), and the bifurcation parameter \(b\). For a finite order \(n\) the system is overdetermined and is solved numerically in the least-squares sense; the solution is expected to converge as \(n\) increases. Uniqueness for every truncation order is not guaranteed and is not assumed here.
        
        \subsection{Conditional truncated expressions for the homoclinic orbits}
        
        If a solution \((x_0,y_0,b)\) of the truncated matching system is found, all coefficients \(a_k\), \(b_k\), \(c_k\), \(a_{k,j}\), \(b_{k,j}\), \(c_{k,j}\) are determined. The corresponding truncated expressions of the Shilnikov-type homoclinic orbits are:
        
        For \(t\ge 0\):
        \begin{align}
            u(t)&=\sum_{k=0}^{n} a_k e^{k\lambda_1 t},\label{homoclinic-positive-u}\\
            v(t)&=\sum_{k=0}^{n} b_k e^{k\lambda_1 t},\label{homoclinic-positive-v}\\
            w(t)&=\sum_{k=0}^{n} c_k e^{k\lambda_1 t}.\label{homoclinic-positive-w}
        \end{align}
        
        For \(t<0\):
        \begin{align}
            u(t)&=\sum_{k=0}^{n}\sum_{j=0}^{n-k} a_{k,j} e^{(k\lambda_2+j\lambda_3)t},\label{homoclinic-negative-u}\\
            v(t)&=\sum_{k=0}^{n}\sum_{j=0}^{n-k} b_{k,j} e^{(k\lambda_2+j\lambda_3)t},\label{homoclinic-negative-v}\\
            w(t)&=\sum_{k=0}^{n}\sum_{j=0}^{n-k} c_{k,j} e^{(k\lambda_2+j\lambda_3)t}.\label{homoclinic-negative-w}
        \end{align}
        
        Since \(\lambda_2\) and \(\lambda_3\) are complex conjugates, the negative-time solution can be written in real trigonometric form. For \(u^{[-]}(t)\):
        \begin{align}
            u^{[-]}(t)&=\sum_{k=0}^{n}\sum_{j=0}^{n-k} \Big\{\operatorname{Re}(a_{k,j})\cos\big[\operatorname{Im}(k\lambda_2+j\lambda_3)t\big]\nonumber\\
            &\qquad\qquad-\operatorname{Im}(a_{k,j})\sin\big[\operatorname{Im}(k\lambda_2+j\lambda_3)t\big]\Big\} e^{\operatorname{Re}(k\lambda_2+j\lambda_3)t}.
            \label{homoclinic-u-real}
        \end{align}
        
        For \(v^{[-]}(t)\):
        \begin{align}
            v^{[-]}(t)&=\sum_{k=0}^{n}\sum_{j=0}^{n-k} \Big\{\operatorname{Re}(b_{k,j})\cos\big[\operatorname{Im}(k\lambda_2+j\lambda_3)t\big]\nonumber\\
            &\qquad\qquad-\operatorname{Im}(b_{k,j})\sin\big[\operatorname{Im}(k\lambda_2+j\lambda_3)t\big]\Big\} e^{\operatorname{Re}(k\lambda_2+j\lambda_3)t}.
            \label{homoclinic-v-real}
        \end{align}
        
        For \(w^{[-]}(t)\):
        \begin{align}
            w^{[-]}(t)&=\sum_{k=0}^{n}\sum_{j=0}^{n-k} \Big\{\operatorname{Re}(c_{k,j})\cos\big[\operatorname{Im}(k\lambda_2+j\lambda_3)t\big]\nonumber\\
            &\qquad\qquad-\operatorname{Im}(c_{k,j})\sin\big[\operatorname{Im}(k\lambda_2+j\lambda_3)t\big]\Big\} e^{\operatorname{Re}(k\lambda_2+j\lambda_3)t}.
            \label{homoclinic-w-real}
        \end{align}
        
        Finally, the complete homoclinic orbit in the original coordinates is obtained by applying the inverse translation:
        \begin{equation}
            x(t)=x^{*}+u(t),\qquad y(t)=y^{*}+v(t),\qquad z(t)=z^{*}+w(t).
            \label{inverse-translation}
        \end{equation}
        
        \subsection{Numerical implementation procedure}
        
        The calculation of the homoclinic orbits can be implemented by the following procedure:
            (1)  Input: All system parameters except the bifurcation parameter (e.g., \(a\), \(a_1\), \(G\) for system (\ref{eq1})).
            (2)  Solve: Use Newton's method to solve the algebraic system consisting of (\ref{pade-1D-matrix}), (\ref{pade-1D-matrix-v}), (\ref{pade-1D-matrix-w}), (\ref{pade-2D-matrix}), (\ref{pade-2D-matrix-v}), (\ref{pade-2D-matrix-w}), and (\ref{connection-conditions}) for the unknowns \(x_0\), \(y_0\), and the bifurcation parameter \(b\).
            (3)  Output: Substitute the obtained coefficients into (\ref{homoclinic-positive-u})-(\ref{homoclinic-positive-w}) and (\ref{homoclinic-negative-u})-(\ref{homoclinic-negative-w}) to obtain the analytical expressions of the homoclinic orbits.
            (4)  Plot: Generate the three-dimensional phase diagram of the homoclinic orbit over \(t\in(-\infty,+\infty)\).
        
        For a solution of the truncated matching system, this procedure yields the bifurcation parameter and the initial point; the accuracy is controlled by the truncation order \(n\). The construction follows Feng et al. \cite{Feng2013}.

        \section{Möbius band formation in torus evolution: theoretical analysis}\label{Appendix4}

        In this appendix, we provide a theoretical framework for understanding the topological transition from a conventional torus to a Möbius-band-shaped torus observed in Sec.~\ref{Mobius} (Fig.~\ref{Fig3}). The analysis is based on the theory of torus bifurcations in three-dimensional nonlinear dynamical systems, particularly the classification of quasi-periodic bifurcations using the Dominant Lyapunov Bundle (DLB) method developed by Kamiyama, Komuro, Endo, and Aihara \cite{Kamiyama2014, Komuro2016}.

        \subsection{Poincaré section and invariant closed curves}
        
        For the three-dimensional autonomous system (\ref{eq1}), a quasi-periodic motion corresponds to a two-dimensional torus \(\mathbb{T}^2\) in the phase space \(\mathbb{R}^3\). To analyze the stability and bifurcations of such a torus, we introduce a Poincaré section \(\Sigma\) transverse to the flow. On this section, the two-dimensional torus appears as a one-dimensional invariant closed curve (ICC), denoted by \(\gamma\):    
        \begin{equation}
            \gamma = \left\{ \mathbf{x} \in \Sigma \subset \mathbb{R}^2 : \mathbf{x} = \mathbf{r}(\theta),\ \theta \in [0, 2\pi) \right\},
            \label{D1}
        \end{equation}    
        where \(\mathbf{r}(\theta+2\pi)=\mathbf{r}(\theta)\) is a smooth parametrization of the ICC.    
        The dynamics on the Poincaré section is governed by a two-dimensional discrete-time map (the Poincaré map):
        \begin{equation}
            \mathbf{x}_{n+1} = \mathbf{P}(\mathbf{x}_n), \qquad \mathbf{x}_n \in \Sigma \subset \mathbb{R}^2,
            \label{D2}
        \end{equation}    
        where \(\mathbf{P} = \Phi_{T(\mathbf{x})}\) is the return map induced by the flow of system (\ref{eq1}), with \(T(\mathbf{x})\) being the first return time to \(\Sigma\).
        
        The ICC \(\gamma\) is an invariant set of \(\mathbf{P}\), i.e., \(\mathbf{P}(\gamma) = \gamma\). The dynamics restricted to \(\gamma\) is conjugate to a circle map:    
        \begin{equation}
            \theta_{n+1} = \theta_n + \rho(\theta_n),
            \label{D3}
        \end{equation}    
        where \(\rho(\theta)\) is the rotation number, defined as    
        \begin{equation}
            \rho = \lim_{n\to\infty} \frac{\theta_n - \theta_0}{n}.
            \label{D4}
        \end{equation}
        
        When \(\rho\) is irrational, the motion on \(\gamma\) is quasi-periodic; when \(\rho = p/q\) is rational (mode-locked), \(\gamma\) contains periodic orbits of period \(q\).    
        \subsection{Linearization and the tangent bundle}    
        To study the stability of the ICC \(\gamma\), we linearize the Poincaré map \(\mathbf{P}\) around \(\gamma\). For each point \(\mathbf{r}(\theta) \in \gamma\), the tangent space \(T_{\mathbf{r}(\theta)}\Sigma\) can be decomposed into two orthogonal directions:    
        \begin{equation}
            T_{\mathbf{r}(\theta)}\Sigma = E^{\parallel}(\theta) \oplus E^{\perp}(\theta),
            \label{D5}
        \end{equation}    
        where \(E^{\parallel}(\theta) = \operatorname{span}\{\mathbf{r}'(\theta)\}\) is the direction tangent to the ICC (the \textit{neutral direction}), and \(E^{\perp}(\theta)\) is the direction normal to the ICC (the \textit{transverse direction}), which determines the stability of \(\gamma\).
        
        The tangent vector along the ICC is given by    
        \begin{equation}
            \mathbf{e}_\parallel(\theta) = \frac{\mathbf{r}'(\theta)}{\|\mathbf{r}'(\theta)\|},
            \label{D6}
        \end{equation}    
        and the normal vector is obtained by a \(90^\circ\) rotation in \(\Sigma\):    
        \begin{equation}
            \mathbf{e}_\perp(\theta) = R_{90^\circ}\, \mathbf{e}_\parallel(\theta),
            \qquad R_{90^\circ} = \begin{bmatrix} 0 & -1 \\ 1 & 0 \end{bmatrix}.
            \label{D7}
        \end{equation}
        
        In the basis \(\{\mathbf{e}_\parallel(\theta), \mathbf{e}_\perp(\theta)\}\), the Jacobian matrix of the Poincaré map at \(\mathbf{r}(\theta)\) takes the block upper-triangular form:    
        \begin{equation}
            D\mathbf{P}(\mathbf{r}(\theta)) = 
            \begin{bmatrix}
                1+\rho'(\theta) & J_{12}(\theta) \\
                0 & \lambda_\perp(\theta)
            \end{bmatrix},
            \label{D8}
        \end{equation}    
        where the neutral entry is \(1+\rho'(\theta)\); it reduces to \(1\) for a rigid rotation (\(\rho'=0\)) and does not affect the classification of the transverse bundle. \(\lambda_\perp(\theta)\) is the transverse contraction/expansion rate. The off-diagonal term \(J_{12}(\theta)\) represents the coupling between the neutral and transverse directions.    
        \subsection{The Dominant Lyapunov Bundle (DLB)}    
        The transverse direction \(E^{\perp}(\theta)\) as \(\theta\) varies along the ICC forms a one-dimensional real vector bundle over the circle \(S^1\):    
        \begin{equation}
            \mathcal{E} = \bigcup_{\theta \in S^1} E^{\perp}(\theta) \to S^1.
            \label{D9}
        \end{equation}
        
        This bundle is called the Dominant Lyapunov Bundle (DLB) of the ICC \cite{Kamiyama2014}. The DLB captures the essential stability properties of the ICC and determines the possible bifurcations it can undergo.
        
        The DLB is a one-dimensional real vector bundle over the circle. Topologically there are only two isomorphism classes of such a bundle: the trivial bundle (annulus) and the non-orientable bundle (Möbius band). Following Kamiyama et al. \cite{Kamiyama2014, Komuro2016}, one further distinguishes four \emph{dynamical} types according to the orientation of the return map:
            (1) Type \(A^+\) (annulus, orientation preserving): the bundle is trivial and the monodromy preserves orientation.        
            (2) Type \(A^-\) (annulus, orientation reversing): the bundle is still trivial (an annulus), but the dynamics reverses orientation; this is a dynamical distinction from \(A^+\), not a different bundle.        
           (3) Type \(M\) (Möbius band): the bundle is non-orientable; its \(\mathbb{Z}_2\) holonomy is \(-1\).
            (4) Type \(F\) (focus): a degenerate case in the full tangent dynamics, not a one-dimensional DLB; it is not used in the present analysis.
        These four types can be distinguished by the behavior of the transverse vector under one full revolution around the ICC (\(\theta \to \theta+2\pi\)).
        
        \subsection{Mathematical characterization of the DLB types}
        
        Let \(\mathbf{v}(\theta) \in E^{\perp}(\theta)\) be a nonzero transverse vector. After one complete traversal of the ICC, the vector is transported by the linearized Poincaré map to \(\mathbf{v}(\theta+2\pi)\). The relationship between \(\mathbf{v}(\theta+2\pi)\) and \(\mathbf{v}(\theta)\) can be written as:    
        \begin{equation}
            \mathbf{v}(\theta+2\pi) = \mu \, \mathbf{v}(\theta),
            \label{D10}
        \end{equation}    
        where \(\mu \in \mathbb{R}\setminus\{0\}\) is the monodromy multiplier (or Floquet multiplier) of the DLB.
        
        The stability of the ICC is controlled by the normal multiplier \(\mu\), whereas the topological type of the DLB is controlled separately by its \(\mathbb{Z}_2\) holonomy:       
            (1) If the holonomy is \(+1\), the bundle is trivial (an annulus); it is of type \(A^+\) when the return map preserves orientation and \(A^-\) when it reverses orientation.
            (2) If the holonomy is \(-1\), the bundle is non-orientable and of type \(M\) (Möbius band).
            (3) The ICC is attracting for \(|\mu|<1\) and repelling for \(|\mu|>1\); \(\mu=-1\) is a flip (period-doubling) of the ICC.  
        
        In particular, the sign of \(\mu\) alone does not determine whether the bundle is Möbius: a negative \(\mu\) with trivial holonomy is an \(A^-\) annulus, not an \(M\) bundle. The key topological distinction is that \(A^+\) and \(A^-\) have an annular (orientable) DLB, while \(M\) has a Möbius (non-orientable) DLB.    
        \subsection{The double-covering bifurcation and Möbius band formation}
        
        A double-covering bifurcation (also called torus doubling bifurcation or length-doubling bifurcation) of a two-dimensional torus in a flow is associated with the DLB combination \(A^-\times M\) (with \(M\times A^-\) and \(M\times M\) equivalent) \cite{Kamiyama2014}. A necessary local condition is that the normal multiplier crosses \(-1\):
        \begin{equation}
            \mu = -1.
            \label{D11}
        \end{equation}
        This is a flip of the ICC. Whether the flip produces a length-doubling (Möbius) or a loop-doubling depends on the DLB type; the condition \(\mu=-1\) alone is not sufficient to identify a Möbius bundle.
        \subsubsection{Post-bifurcation state (\(M\) DLB)}
        
        After the bifurcation (\(b > b_{\text{DC}}\)), the DLB becomes type \(M\) (Möbius band). The ICC \(\gamma\) loses stability in the transverse direction in a specific way: instead of splitting into two disjoint ICCs (which would be a loop-doubling bifurcation), the original ICC undergoes a length-doubling bifurcation, where it transforms into a single ICC \(\gamma'\) of twice the original length that traverses the Möbius band twice \cite{Patra2017, Mondal2017}.
        
        Topologically, the new ICC \(\gamma'\) is a simple closed curve that covers the original \(\gamma\) twice. The neighborhood of \(\gamma'\) in \(\Sigma\) is a Möbius band. In the full three-dimensional phase space, the original torus \(\mathbb{T}^2\) evolves into a Möbius-band-shaped torus \cite{Muni2024}.    
        \subsection{Geometric interpretation: holonomy and twist}
        
        The distinction between an annulus and a Möbius band can be understood in terms of the holonomy (or twist) of the DLB along the ICC.
        
        Define the local twisting angle \(\alpha(\theta)\) of the DLB at point \(\mathbf{r}(\theta)\) as the angle between the transverse vector \(\mathbf{v}(\theta)\) and its image under parallel transport along a small segment of \(\gamma\). The total holonomy after one full revolution is    
        \begin{equation}
            \Delta \alpha = \oint_\gamma \kappa(\theta)\,d\theta,
            \label{D13}
        \end{equation}    
        where \(\kappa(\theta)\) is the local curvature of the DLB (the rate of twisting per unit arc length along \(\gamma\)).
        
        For intuition, one may choose a local trivialization and measure the twist angle \(\Delta\alpha\) accumulated over one revolution. With this convention, the DLB type is determined by \(\Delta\alpha\) modulo \(2\pi\):    
        \begin{equation}
            \text{DLB type} =
            \begin{cases}
                A^+ \text{ or } A^-, & \Delta \alpha = 2\pi n \quad (n \in \mathbb{Z}), \\[4pt]
                M \text{ (Möbius band)}, & \Delta \alpha = (2n+1)\pi \quad (n \in \mathbb{Z}).
            \end{cases}
            \label{D14}
        \end{equation}
        
        The rigorous invariant is the \(\mathbb{Z}_2\) holonomy \(\operatorname{hol}(\mathcal{E})=\pm1\); the continuous angle is only a convenient representation in a chosen trivialization. A Möbius band corresponds to a half-twist, \(\operatorname{hol}(\mathcal{E})=-1\), which is precisely what gives it its non-orientable character.    
        \subsection{Relation to the system's variational equation}
        
        For system (\ref{eq1}), the DLB and its holonomy can be computed from the variational equation along the quasi-periodic orbit. Let \(\boldsymbol{\gamma}(t) = (x(t), y(t), z(t))\) be a trajectory on the two-dimensional torus (quasi-periodic orbit) with period \(T\) in the Poincaré section sense. The variational equation is    
        \begin{equation}
            \dot{\boldsymbol{\xi}}(t) = D\mathbf{f}(\boldsymbol{\gamma}(t))\,\boldsymbol{\xi}(t),
            \label{D15}
        \end{equation}    
        where \(\boldsymbol{\xi}(t) \in \mathbb{R}^3\) is a perturbation vector, and \(D\mathbf{f}\) is the \(3\times 3\) Jacobian matrix of system (\ref{eq1}):    
        \begin{equation}
            D\mathbf{f}(x,y,z) = 
            \begin{bmatrix}
                -a & -2y & -2z \\
                y - bz & x - 1 & -bx \\
                by + z & bx & x - 1
            \end{bmatrix}.
            \label{D16}
        \end{equation}
        
        The variational equation has one neutral direction corresponding to the flow direction (the vector field \(\mathbf{f}(\boldsymbol{\gamma}(t))\) itself). The remaining two-dimensional subspace is transverse to the flow. On the Poincaré section \(\Sigma\), this two-dimensional transverse subspace reduces to the one-dimensional DLB \(E^{\perp}(\theta)\) plus the direction along the ICC (which is the intersection of the flow-neutral direction with \(\Sigma\)).
        
        The monodromy matrix of the variational equation over one period \(T\) is    
        \begin{equation}
            \Phi(T) = \mathcal{T} \exp\left( \int_0^T D\mathbf{f}(\boldsymbol{\gamma}(t))\,dt \right),
            \label{D17}
        \end{equation}    
        where \(\mathcal{T}\) denotes time-ordering. The eigenvalues of \(\Phi(T)\) are:    
          (1) \(\lambda_0 = 1\) (corresponding to the flow direction),
          (2) \(\lambda_\parallel\) (along the ICC direction on \(\Sigma\)),
           (3) \(\lambda_\perp\) (transverse to the ICC, i.e., the DLB monodromy multiplier).
       
        A flip of the ICC occurs when \(\lambda_\perp = -1\). In the double-covering case the DLB is of type \(M\) (or the bifurcation is of the \(A^-\times M\) type); the equality \(\lambda_\perp=-1\) alone does not prove that the bundle becomes Möbius, because a flip with a trivial DLB gives a loop-doubling instead.
        \subsection{Connection to the numerical observations in Fig.~\ref{Fig3}}
        
        The theoretical framework developed above provides a framework for interpreting the numerical observations in Fig.~\ref{Fig3}. As the bifurcation parameter \(b\) varies, the DLB of the ICC can change type; the comparison below is qualitative.
        
        For \(b = 0.1\) (Fig.~\ref{Fig3}d, g), the system is in a quasi-periodic regime with a stable conventional torus. The DLB of the ICC is of type \(A^+\) or \(A^-\) (annulus, orientable). The phase portrait in Fig.~\ref{Fig3}d shows a regular helical torus, and the Poincaré section in Fig.~\ref{Fig3}g displays a simple closed curve (ICC) with an annular neighborhood.
        
        As \(b\) increases toward \(b = 1.105\) (Fig.~\ref{Fig3}e, h), the Poincaré section changes in a way consistent with a transition to a Möbius-type DLB. A flip of the ICC, \(\lambda_\perp = -1\), is a necessary local condition; the Möbius character additionally requires \(\operatorname{hol}(\mathcal{E})=-1\). The phase portrait in Fig.~\ref{Fig3}e is consistent with a surface with the single-sided topology of a Möbius band, and the corresponding Poincaré section in Fig.~\ref{Fig3}h is consistent with the ICC after a length-doubling bifurcation. A definitive verification requires computing \(\lambda_\perp\) and the \(\mathbb{Z}_2\) holonomy along the ICC.
        
        For \(b = 1.915\) (Fig.~\ref{Fig3}f, i), the Poincaré section changes in a way consistent with a reverse transition from type \(M\) back to an annular type. The Möbius-like structure is no longer evident, and the torus appears to return to a conventional topology, as seen in the intersecting-line structure of the phase portrait in Fig.~\ref{Fig3}f and the corresponding Poincaré section in Fig.~\ref{Fig3}i. As above, this is a qualitative interpretation; a quantitative confirmation requires the normal multiplier and holonomy.
        
        This analysis suggests that the appearance of the Möbius band in the low-order atmospheric circulation model is consistent with the theory of torus bifurcations and Lyapunov bundles. The transition from an \(A^\pm\) to an \(M\) type DLB provides a testable interpretation of the topological evolution in Fig.~\ref{Fig3}; a definitive test would require computing \(\lambda_\perp\) and the \(\mathbb{Z}_2\) holonomy along the ICC.    
        \subsection{Summary of the theoretical criteria}
        
        For convenient reference, we summarize the theoretical criteria for Möbius band formation in a three-dimensional autonomous system:    
          (1) The system must have a quasi-periodic attractor corresponding to a two-dimensional torus \(\mathbb{T}^2\) in \(\mathbb{R}^3\).        
           (2)  On a Poincaré section \(\Sigma\), this torus appears as an invariant closed curve (ICC) \(\gamma\).        
           (3)  The DLB of \(\gamma\) (the normal bundle over \(S^1\)) must undergo a transition from type \(A^+\) or \(A^-\) to type \(M\).        
          (4)  A necessary local condition is the flip of the ICC, \(\lambda_\perp = -1\); the Möbius case additionally requires the DLB holonomy \(\operatorname{hol}(\mathcal{E})=-1\) (type \(M\)).        
            (5) After the bifurcation, the ICC undergoes length doubling (not loop doubling), forming a single closed curve of twice the original length whose neighborhood is a Möbius band.        
           (6) In the full phase space, the two-dimensional torus becomes a Möbius-band-shaped torus.      
        
        These criteria are consistent with the numerical sections in Fig.~\ref{Fig3}. A definitive verification, however, would require computing the normal multiplier and the \(\mathbb{Z}_2\) holonomy along the ICC; we leave this computation for future work and do not treat the three selected values of \(b\) as exact bifurcation thresholds.

        \section{Analytical derivation of period-doubling bifurcations}\label{Appendix3}

        In this appendix, we provide a detailed derivation of the amplitude equations governing the period-doubling bifurcations observed in Sec.~\ref{Period-doubling}. The analysis closely follows the method of multiple scales \cite{Nayfeh1973, Belhaq1999}. This section is a formal theoretical derivation and is not used for quantitative predictions. The first-order ansatz below should be read as the fundamental mode together with the harmonics generated at higher order, rather than as a superposition of three independent linear eigenmodes; the coefficients are retained only to show the structure of the flip condition.
        
        Consider system (\ref{eq1}) and focus on the parameter regime near a Hopf bifurcation at \(b=b_H\). Let the fixed point of system (\ref{eq1}) be \(E^*(x^*,y^*,z^*)\). We introduce the translation
        \begin{equation}
            u = x - x^*,\quad v = y - y^*,\quad w = z - z^*,
            \label{C1}
        \end{equation}
        which yields the perturbed system:
        \begin{equation}
            \begin{cases}
                \dot{u} = -a u - 2y^* v - 2z^* w - v^2 - w^2, \\[4pt]
                \dot{v} = (y^* - b z^*) u + (x^*-1) v - b x^* w + u v - b u w, \\[4pt]
                \dot{w} = (b y^* + z^*) u + b x^* v + (x^*-1) w + b u v + u w.
            \end{cases}
            \label{C2}
        \end{equation}
        
        Let \(b = b_H + \epsilon^2 \mu_2\), where \(\epsilon\) is a small bookkeeping parameter. Introduce multiple time scales \(T_n = \epsilon^n t\) (\(n=0,1,2,\dots\)), so that
        \begin{equation}
            \frac{d}{dt} = D_0 + \epsilon D_1 + \epsilon^2 D_2 + \cdots,
            \label{C3}
        \end{equation}
        with \(D_n = \partial/\partial T_n\). Expand the state variables as
        \begin{equation}
            u = \sum_{n=1}^{\infty} \epsilon^n u_n,\quad
            v = \sum_{n=1}^{\infty} \epsilon^n v_n,\quad
            w = \sum_{n=1}^{\infty} \epsilon^n w_n.
            \label{C4}
        \end{equation}

        \subsection{Order \(\mathcal{O}(\epsilon)\): Linear solution}

        Substituting (C4) into (C2) and collecting terms of \(\mathcal{O}(\epsilon)\), we obtain
        \begin{equation}
            D_0 \mathbf{U}_1 = J_H \mathbf{U}_1,
            \label{C5}
        \end{equation}
        where \(\mathbf{U}_1 = (u_1,v_1,w_1)^T\) and \(J_H\) is the Jacobian matrix evaluated at \(b=b_H\):
        \begin{equation}
            J_H = \begin{bmatrix}
                -a & -2y^* & -2z^* \\
                y^* - b_H z^* & x^*-1 & -b_H x^* \\
                b_H y^* + z^* & b_H x^* & x^*-1
            \end{bmatrix}.
            \label{C6}
        \end{equation}
        At the Hopf bifurcation, \(J_H\) has a pair of purely imaginary eigenvalues \(\pm i\omega\) and one real eigenvalue \(\lambda_1\). For a standard supercritical Hopf bifurcation in \(\mathbb{R}^3\), \(\lambda_1<0\); in the present parameter set, however, \(\lambda_1\simeq+1.41\) at \(b_H\simeq0.718\), so the center-manifold reduction describes only the two-dimensional neutral subspace. This is a further reason why the amplitude equations are not quantitatively applicable to the fully developed orbit at \(b\simeq4\). To capture both the fundamental and subharmonic resonances, we take the first-order solution as a superposition of modes:
        \begin{equation}
            \mathbf{U}_1 = \sum_{j=1}^{3} \mathbf{v}_j \left[ A_j(T_2) e^{i \frac{j}{q} \omega T_0} + \text{c.c.} \right],
            \label{C7}
        \end{equation}
        where \(q\) is an integer (\(q=1\) for period-1, \(q=2\) for period-2), \(\mathbf{v}_j\) are coefficient vectors associated with the harmonic \(j\omega/q\), and \(A_j\) are complex amplitudes depending on the slow time \(T_2\). Only the \(j=1\) vector is a linear eigenvector of \(J_H\); the \(j>1\) vectors represent harmonic corrections generated at higher order, not additional linear eigenmodes. Modes with \(j/q \notin \mathbb{Z}\) are omitted.
        
        \subsection{Order \(\mathcal{O}(\epsilon^2)\): Second-order solution}

        At \(\mathcal{O}(\epsilon^2)\), the equation takes the form
        \begin{equation}
            D_0 \mathbf{U}_2 - J_H \mathbf{U}_2 = \mathbf{N}_2(\mathbf{U}_1),
            \label{C8}
        \end{equation}
        where \(\mathbf{N}_2\) contains quadratic terms such as \(u_1^2, v_1^2, w_1^2, u_1v_1, u_1w_1, v_1w_1\). By solving (C8) via the method of undetermined coefficients, we obtain \(\mathbf{U}_2\) as a sum of harmonic terms:
        \begin{equation}
            \mathbf{U}_2 = \sum_{m,n} \mathbf{W}_{mn} A_m A_n e^{i (m+n)\omega T_0/q} + \sum_{m,n} \mathbf{V}_{mn} A_m \bar{A}_n e^{i (m-n)\omega T_0/q},
            \label{C9}
        \end{equation}
        where \(\mathbf{W}_{mn}\) and \(\mathbf{V}_{mn}\) are coefficient vectors determined by algebraic linear systems.
        
        \subsection{Order \(\mathcal{O}(\epsilon^3)\): Solvability and amplitude equations}

        At \(\mathcal{O}(\epsilon^3)\), we have
        \begin{equation}
            D_0 \mathbf{U}_3 - J_H \mathbf{U}_3 = \mathbf{N}_3(\mathbf{U}_1,\mathbf{U}_2,D_2\mathbf{U}_1),
            \label{C10}
        \end{equation}
        where \(\mathbf{N}_3\) includes cubic terms from \(\mathbf{U}_1^3\) and \(\mathbf{U}_1\mathbf{U}_2\), as well as \(D_2\mathbf{U}_1\) terms. According to the Fredholm alternative, a bounded periodic solution exists if the right-hand side is orthogonal to the nullspace of the adjoint operator of \(D_0 - J_H\). This yields the solvability conditions:
        \begin{equation}
            \langle \boldsymbol{\psi}_j, \mathbf{N}_3 \rangle = 0,\quad j=1,2,3,
            \label{C11}
        \end{equation}
        where \(\boldsymbol{\psi}_j\) are the harmonic projection vectors; only the \(j=1\) vector is a left eigenvector of \(J_H\). Substituting \(A_j = \frac{1}{2} a_j e^{i\beta_j}\) (with \(a_j,\beta_j \in \mathbb{R}\)) and separating real and imaginary parts, we obtain the real amplitude equations. For \(q=1\), the system reduces to a single amplitude equation:
        \begin{equation}
            \frac{d a_1}{dT_2} = \mu_2 a_1 + \alpha a_1^3,
            \label{C12a}
        \end{equation}
        while for \(q=2\), we write the resulting coupled system schematically as
        \begin{align}
            \frac{d a_1}{dT_2} &= \mu_2 a_1 + \alpha_1 a_1^3 + \alpha_2 a_2^2 a_1 + \alpha_3 a_3^2 a_1 + \alpha_4 a_2^2 a_3 + \alpha_5 a_1^2 a_3, \label{C12b}\\
            \frac{d a_2}{dT_2} &= \mu_2 a_2 + \beta_1 a_2^3 + \beta_2 a_1^2 a_2 + \beta_3 a_1 a_2 a_3 + \beta_4 a_3^2 a_2, \label{C12c}\\
            \frac{d a_3}{dT_2} &= \mu_2 a_3 + \gamma_1 a_3^3 + \gamma_2 a_2^2 a_1 + \gamma_3 a_1^2 a_3 + \gamma_4 a_2^2 a_3 + \gamma_5 a_1^3. \label{C12d}
        \end{align}
        The coefficients \(\alpha_i, \beta_i, \gamma_i\) are functions of the system parameters \(a, a_1, G, b_H\) and the eigenvector components. For the specific parameter set \(a=0.002, a_1=8, G=4\), solving the Hopf condition \(\operatorname{Re}\lambda_{2,3}=0\) on the relevant equilibrium branch gives \(b_H\simeq0.718\); the third eigenvalue at this point is positive. The trace condition \(\operatorname{tr}(J_H)=0\) is not the Hopf condition and would give the incorrect value \(b_H\simeq1.41\).
        
        \subsection{Steady-state analysis and critical bifurcation values}

        Setting \(d a_i/dT_2 = 0\) in (C12a) for \(q=1\), the nontrivial steady state satisfies
        \begin{equation}
            \mu_2 + \alpha a_1^2 = 0.
            \label{C13}
        \end{equation}
        Linearizing (C12a) around this steady state gives the characteristic multiplier. The stability boundary (where the multiplier crosses \(-1\)) yields the condition for the first period-doubling:
        \begin{equation}
            -1 + C_1 \mu_{\mathrm{PD1}} + C_2 \mu_{\mathrm{PD1}}^3 = 0,
            \label{C14}
        \end{equation}
        with
        \begin{equation}
            C_1 = \frac{4}{3}\frac{\alpha}{\alpha'},\quad C_2 = \frac{4}{3}\frac{\alpha''}{\alpha'},
        \end{equation}
        where \(\alpha'\) and \(\alpha''\) are coefficients obtained from the expansion of the characteristic polynomial.
        
        For \(q=2\), setting the right-hand side of (C12b)-(C12d) to zero and solving for \(a_1,a_2,a_3\) yields steady-state amplitudes proportional to \(\sqrt{\mu_2}\):
        \begin{equation}
            a_1 = p_1 \sqrt{\mu_2},\quad a_2 = p_2 \sqrt{\mu_2},\quad a_3 = p_3 \sqrt{\mu_2},
            \label{C15}
        \end{equation}
        where \(p_1,p_2,p_3\) are constants determined by solving the algebraic system. Substituting (C15) into the linearized stability matrix of (C12b)-(C12d), the condition for the second period-doubling (where the Floquet multiplier crosses \(-1\)) gives
        \begin{equation}
            -1 + C_3 \mu_{\mathrm{PD2}} + C_4 \mu_{\mathrm{PD2}}^3 = 0,
            \label{C16}
        \end{equation}
        with constants
        \begin{equation}
            C_3 = \frac{4}{3}\frac{\beta_1 p_2^2 + \alpha_1 p_1^2 + \alpha_2 p_2^2 + \alpha_3 p_3^2}{p_1^2},\quad
            C_4 = \frac{4}{3}\frac{\beta_1' p_2^4 + \alpha_1' p_1^4 + \cdots}{p_1^2}.
        \end{equation}
        
        A quantitative evaluation of (C14) and (C16) would require the coefficients \(C_1,\dots,C_4\), which are not derived at the order retained here. More importantly, the first flip occurs at \(b=4.04880\), whereas \(b_H\simeq0.718\), so \(b-b_H\simeq3.33\) is not small and the multiple-scale expansion is far outside its asymptotic range. We therefore do not quote numerical values from (C14)--(C16). The thresholds used in this work are obtained by numerical continuation (Sec.~\ref{Period-doubling}). The derivation follows the procedure of Belhaq et al. \cite{Belhaq1999} and is included to show the structure of the flip condition, not as a predictive tool.
        
\section{Derivation of critical scaling laws for period-doubling and homoclinic bifurcations}\label{app:critical-scaling}

In this appendix we derive the scaling laws used in Sec.~\ref{sec:critical} and clarify the distinction between local and accumulation-point exponents.

\subsection{Period-doubling cascade}

\subsubsection{Feigenbaum renormalization}

Consider a one-parameter family of one-dimensional maps \(f_\mu(x)\) with a quadratic maximum. Feigenbaum's renormalization theory \cite{Feigenbaum1978,Feigenbaum1980} is based on the period-doubling operator
\begin{equation}
    \mathcal{R}[f](x) = -\alpha\, f\!\left(f\!\left(-\frac{x}{\alpha}\right)\right),
    \label{R-operator}
\end{equation}
where \(\alpha\) is the spatial rescaling factor. At the accumulation point the operator has a fixed point \(f_*\),
\begin{equation}
    \mathcal{R}[f_*](x) = f_*(x).
    \label{R-fixed}
\end{equation}
Linearizing \(\mathcal{R}\) about \(f_*\) gives one relevant eigenvalue \(\delta=4.669201609\ldots\), which controls the parameter sequence,
\begin{equation}
    b_\infty-b_n = C\,\delta^{-n},
    \label{bn-scaling}
\end{equation}
and the spatial scaling factor \(\alpha=2.502907875\ldots\), which controls the orbital rescaling. These constants are universal for maps with a quadratic maximum.

\subsubsection{Period exponent at the accumulation point}

The \(2^n\)-periodic orbit at the \(n\)-th flip has period
\begin{equation}
    T_n = 2^n T_0,
    \label{Tn-2n}
\end{equation}
where \(T_0\) is the period of the original orbit. Taking logarithms in (\ref{bn-scaling}) gives
\(n = \left[\ln C-\ln(b_\infty-b_n)\right]/\ln\delta\), and therefore
\begin{equation}
    T_n \propto (b_\infty-b_n)^{-\nu_T},
    \qquad
    \nu_T = \frac{\ln 2}{\ln\delta}=0.449807\ldots.
    \label{nuT-scaling}
\end{equation}
This is the exponent that governs the divergence of the period (the characteristic time of the cascade) at the accumulation point. It is \emph{not} the relaxation-time exponent of a single flip.

\subsubsection{Local flip exponent}

Near an individual period-doubling \(b_n\), the Floquet multiplier crosses \(-1\) transversally:
\begin{equation}
    \Lambda(b) = -1 + c\,(b-b_n) + \mathcal{O}\!\left((b-b_n)^2\right),
    \qquad c\neq0.
    \label{flip-multiplier}
\end{equation}
The relaxation time of the period-\(2^n\) orbit is \(\tau=-1/\ln|\Lambda|\). For \(|b-b_n|\ll1\),
\begin{equation}
    \tau \simeq \frac{1}{c\,|b-b_n|},
    \label{tau-local}
\end{equation}
so the local exponent is \(\nu_{\rm loc}=1\). This normal-form result applies only in a small neighborhood of \(b_n\) and should not be extrapolated to \(b_\infty\).

\subsubsection{Lyapunov exponent}

Above the accumulation point, the maximal Lyapunov exponent measures the exponential separation of nearby trajectories per iteration. The standard Feigenbaum scaling is \cite{Feigenbaum1978,Feigenbaum1980}
\begin{equation}
    L_{\max}(b) \propto (b-b_\infty)^{\gamma},
    \qquad
    \gamma = \frac{\ln 2}{\ln\delta}=0.449807\ldots.
    \label{gamma-scaling}
\end{equation}
The exponent is the ratio of the logarithms of the period-doubling factor \(2\) and the parameter factor \(\delta\). A direct renormalization derivation is given by Feigenbaum \cite{Feigenbaum1978}; the result is also discussed in the scaling theory of Huberman and Rudnick. Numerically we obtain \(\gamma=0.440\pm0.005\) (Sec.~\ref{sec:critical}), consistent with (\ref{gamma-scaling}).

\subsection{Shilnikov-type homoclinic bifurcation}

\subsubsection{Local dynamics near the saddle-focus}

Consider a three-dimensional autonomous system with a saddle-focus equilibrium at the origin and eigenvalues
\begin{equation}
    \lambda_1=-h<0,\qquad \lambda_{2,3}=g\pm if,
    \qquad h>0,\quad g>0,\quad f\neq0.
    \label{shilnikov-eigen}
\end{equation}
The stable manifold is one-dimensional and the unstable manifold is two-dimensional. A homoclinic orbit exists when these manifolds intersect.

\subsubsection{Logarithmic period divergence}

Let \(\mu=b-b_{\rm hom}\) measure the deviation from the homoclinic parameter value. For \(\mu\neq0\), the distance between the manifolds in a Poincaré section scales linearly with \(\mu\),
\begin{equation}
    \Delta \sim |\mu|,
    \label{Delta-mu}
\end{equation}
provided the intersection is transverse in parameter space. On the stable manifold the trajectory approaches the saddle-focus as
\begin{equation}
    \|\mathbf{x}(t)\| \sim e^{-ht}.
    \label{stable-approach}
\end{equation}
The time needed to travel from distance \(\Delta\) to a fixed small neighborhood is therefore
\begin{equation}
    T_{\rm near} \sim -\frac{1}{h}\ln\Delta
    \sim -\frac{1}{h}\ln|\mu|.
    \label{Tnear-mu}
\end{equation}
The outer part of the orbit contributes a finite constant \(T_0\), so
\begin{equation}
    T(\mu) = T_0 - \frac{1}{h}\ln|\mu| + o(\ln|\mu|).
    \label{T-log-app}
\end{equation}
The logarithmic law requires the Shilnikov condition \(h<g\); for \(h>g\) the homoclinic bifurcation is of saddle type and the period scaling can differ.

For the equilibrium at \(b=1.9\) we have \(h=0.005995\), \(g=14.0016\), and \(f=28.503\), so \(h\ll g\) and the predicted slope is \(1/h\simeq166.8\). This is a theoretical slope for a true homoclinic crossing. As shown in Fig.~S3, the stable orbit at \(b=1.9\) has period \(T=42.159\) and its period varies smoothly with a maximum \(43.294\) near \(b=1.94\); it does not diverge. The stable orbit is therefore a relaxation oscillation that shadows the saddle-focus, distinct from the homoclinic orbit itself. This distinction identifies the observed state as a relaxation oscillation, while the logarithmic law applies to the true homoclinic crossing.

\subsection{Summary}

The period-doubling exponents are \(\delta=4.6692\), \(\nu_T=\gamma=\ln2/\ln\delta=0.449807\), and \(\nu_{\rm loc}=1\). The homoclinic route has no power-law exponent; its period diverges logarithmically with slope \(1/h\). These results are collected in Table~\ref{tab:critical}. The numerical values obtained in this work are \(\delta=4.668\), \(\nu_T=0.451\), \(\gamma=0.440\), and \(\nu_{\rm loc}=0.999\).
	\clearpage
\section*{Supplementary Figures}	
	\begin{figure}[ht]
	\centering
	\includegraphics[width=17cm]{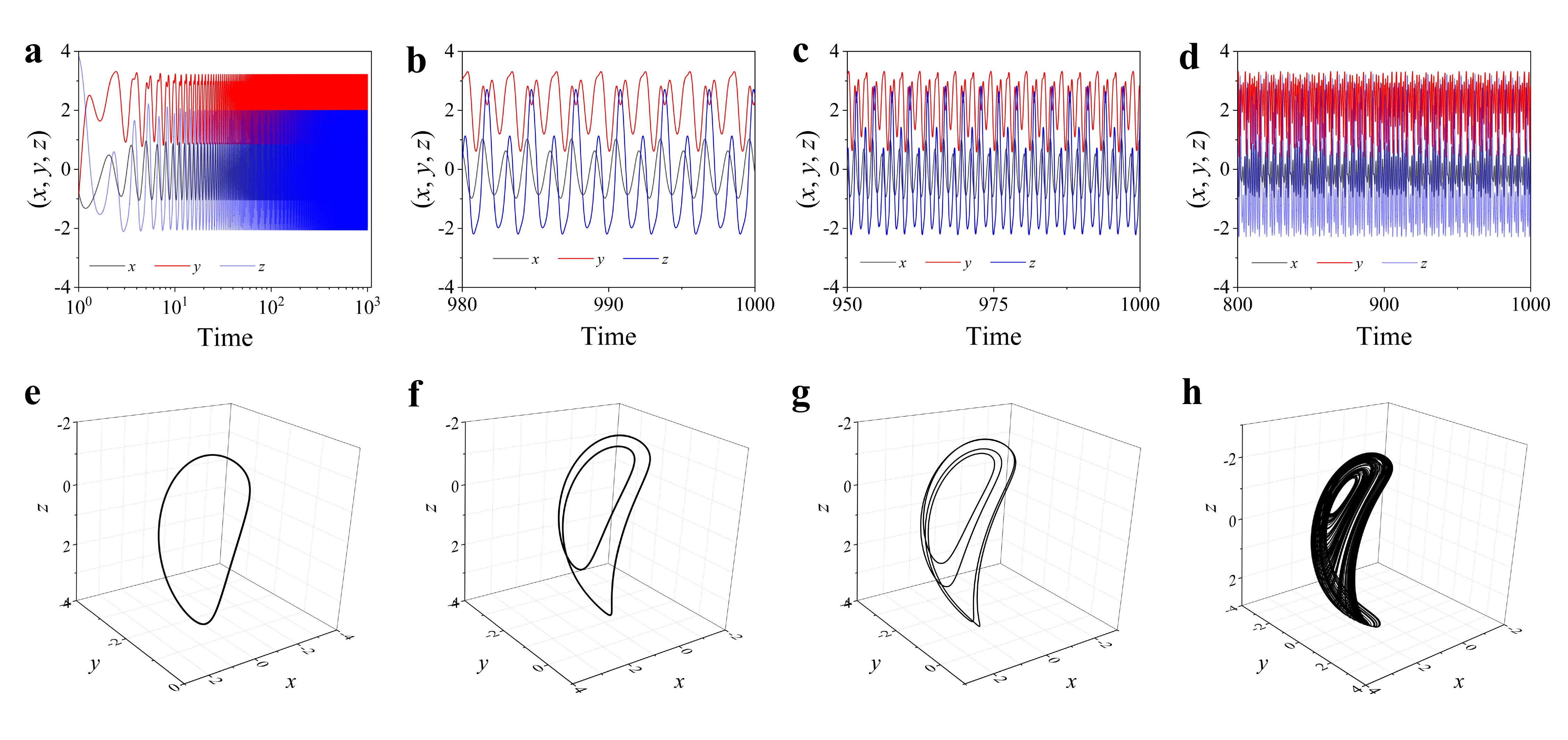}
	\caption{\label{Fig5} Period-doubling bifurcations route to chaos in time series and 3D phase space. (a) Stable periodic oscillation at \( b =3.9 \), followed by period-2 oscillation at \( b =4.3 \) in (b), period-4 oscillation at \( b =4.38 \) in (c), and finally chaos at \( b = 4.7 \) in (d). Panels (e-h) show the corresponding 3D phase portraits. Other parameters are as in Fig.~\ref{Fig6}.}
\end{figure}

	\begin{figure}[ht]
	\centering
	\includegraphics[width=15cm]{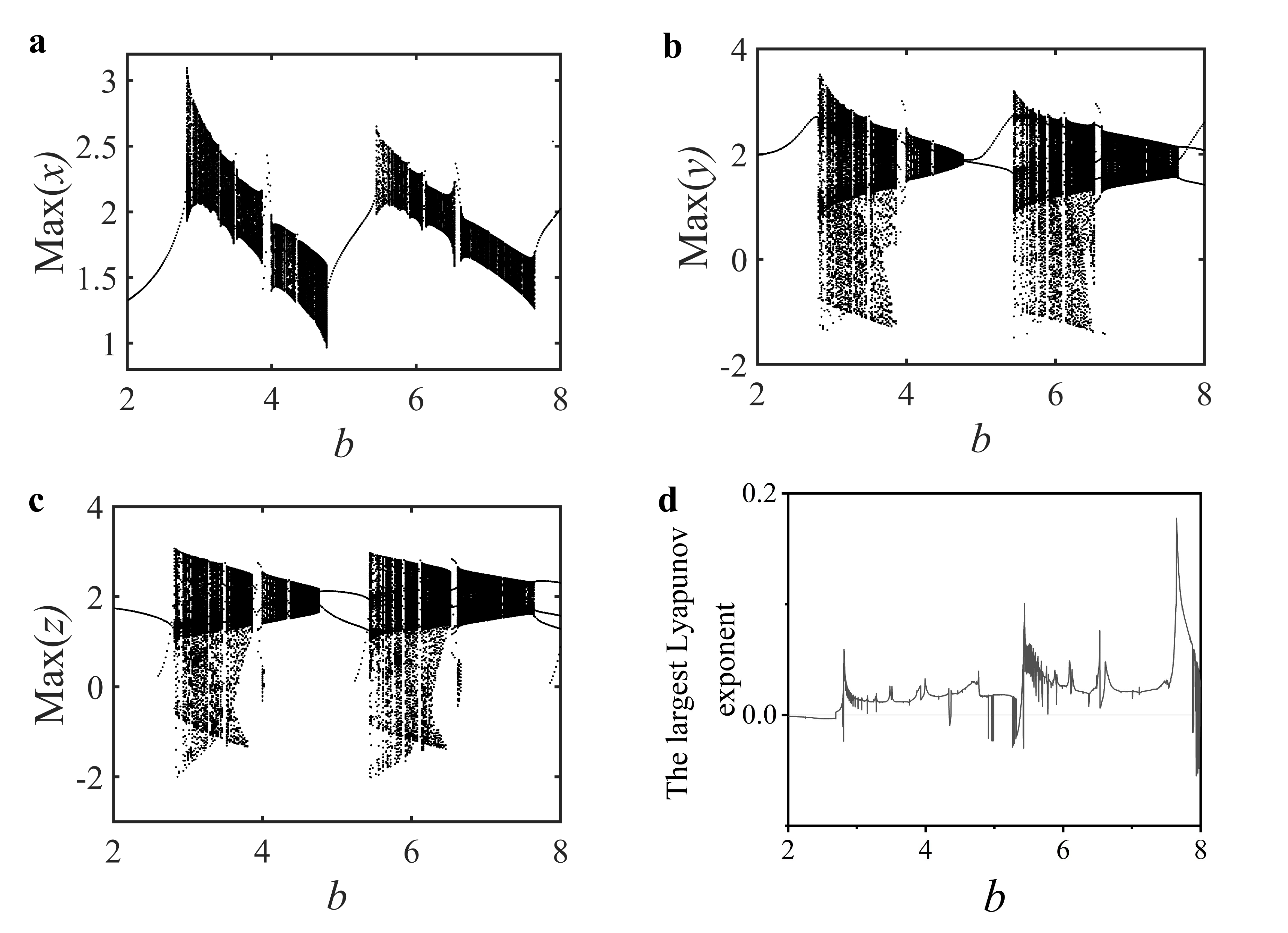}
	\caption{\label{Fig7} Intermittent chaotic bifurcation diagrams corresponding to the variation of parameter \( b \). (a-c) Maxima for the variables \( x \), \( y \), and \( z \), respectively. (d) Bifurcation diagrams Fig.~\ref{Fig7}a-c corresponding to the largest Lyapunov exponent. The parameters \( a = 0.002, a_{1} = 3.6, G = 0.4 \).}
\end{figure}

   \begin{figure}[ht]
	\centering
	\includegraphics[width=17cm]{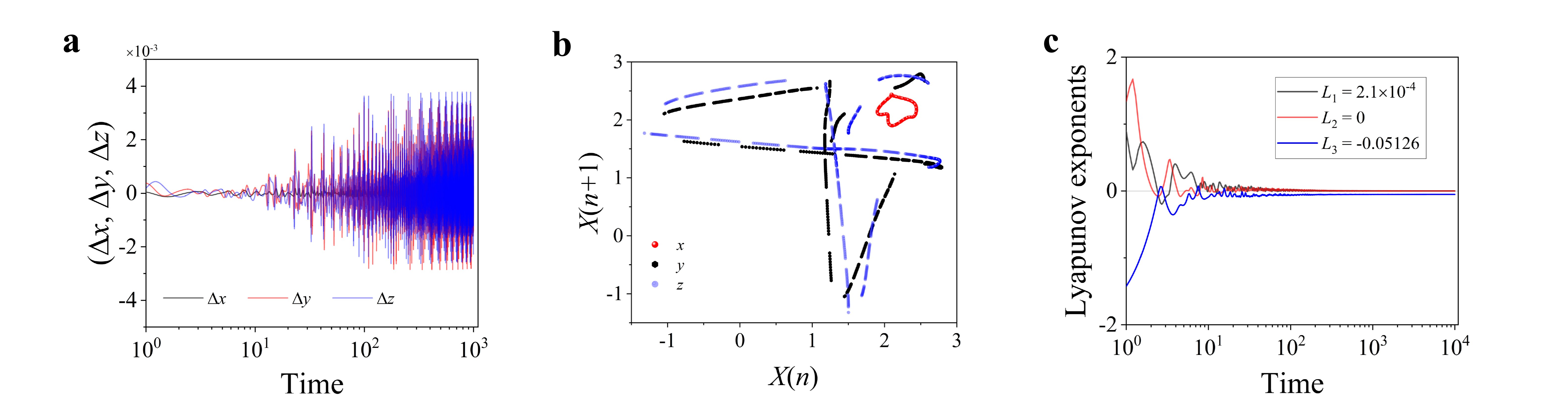}
	\caption{\label{Fig8} Sensitivity analysis on the dynamics of Lorenz 84 model corresponding to the parametric conditions of Fig.~\ref{Fig7}a-c at \( b = 3.3 \). (a) Difference in time series for two close initial conditions: \( (x_{01},y_{01},z_{01}) = (1.1,1.1,1.1) \) and \( (x_{02},y_{02},z_{02}) = (1.1,1.1,1.1001) \). The results show that a tiny change in initial conditions can lead to large differences over time. (b-c) Chaotic dynamics corresponding to Fig.~\ref{Fig7}a-c at \( b = 3.3 \) as shown in the Poincare map and Lyapunov exponents. The parameter values are the same as in Fig.~\ref{Fig7}.}
\end{figure}
		\clearpage
\begin{figure}[ht]
	\centering
	\includegraphics[width=8.5cm]{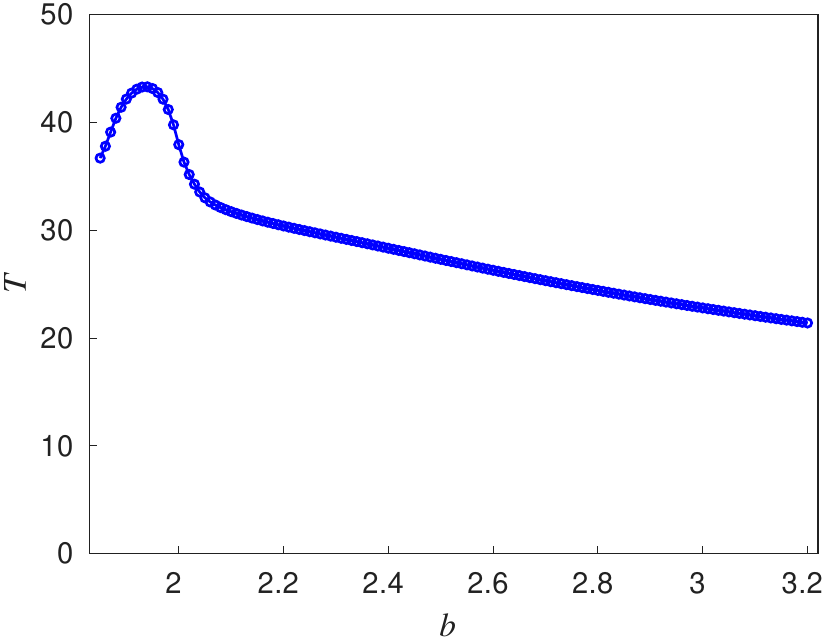}
	\caption{Period of the stable relaxation oscillation near \(b=1.9\) for \(a=0.006\), \(a_1=0.09005\), and \(G=0.202\). The period is smooth and has a maximum \(T=43.294\) near \(b=1.94\); it does not diverge logarithmically. The stable object at \(b=1.9\) (\(T=42.159\)) is therefore a relaxation oscillation that shadows the saddle-focus, distinct from the homoclinic orbit itself. }
	\label{FigS3}
\end{figure}

\end{document}